%% file: main.tex
\documentclass[aps, prl, superscriptaddress, floatfix, 10pt, twocolumn, reprint]{revtex4-2}

\usepackage{graphicx}
\usepackage{xcolor}
\usepackage{transparent}
\usepackage{import}
\usepackage{overpic}
\usepackage{amssymb}
\usepackage{mathtools}
\usepackage{bm}
\usepackage{mathrsfs}
\usepackage{dsfont}
\usepackage{amsthm}
\usepackage{booktabs}
\usepackage{comment}
\usepackage{enumitem}
\usepackage{cancel}

\usepackage[breaklinks=true,colorlinks,citecolor=blue,linkcolor=blue,urlcolor=blue]{hyperref}

\newtheorem{theorem}{Theorem}
\newtheorem{corollary}{Corollary}
\newtheorem{lemma}{Lemma}
\newtheorem{defn}{Definition}

\newcommand{\tr}{\operatorname{Tr}}
\newcommand{\hc}{{\rm H.c.}}
\newcommand{\1}{\mathds{1}}
\renewcommand{\Re}{\operatorname{Re}}
\renewcommand{\Im}{\operatorname{Im}}

\renewcommand{\a}[1]{a^{\vphantom{\dagger}}_{#1}}
\newcommand{\ad}[1]{a^{\dagger}_{#1}}
\renewcommand{\b}[1]{b^{\vphantom{\dagger}}_{#1}}
\newcommand{\bd}[1]{b^{\dagger}_{#1}}
\renewcommand{\H}{{\cal H}}

\newcommand{\G}{{\cal G}}
\newcommand{\C}{{\cal C}}
\newcommand{\D}{{\cal D}}
\newcommand{\M}{{\cal M}}
\renewcommand{\L}{{\cal L}}
\newcommand{\N}{{\cal N}}
\renewcommand{\AA}{{\mathcal A}}
\newcommand{\J}{{\mathcal J}}
\newcommand{\V}{{\cal V}}
\newcommand{\U}{{\cal U}}

\newcommand{\I}{{\cal I}}

\renewcommand{\d}{{\rm d}}
\newcommand{\ev}[1]{\left \langle #1 \right \rangle}
\newcommand{\vev}[1]{\left \langle #1 \right \rangle_0}
\newcommand{\ket}[1]{| #1 \rangle}
\newcommand{\bra}[1]{\langle #1 |}
\newcommand{\tord}{{\mathbb{T}}}
\newcommand{\drot}{{\tilde{\mathbb{T}}}}
\newcommand{\op}{{}\bullet{}}

\newcommand{\sectiontitle}[1]{{\it #1.}}
\newcommand{\cont}{\mathscr{K}}

\newcommand{\sumintscale}{0.7}
\makeatletter
\newsavebox\sumint@box
\newcommand{\sumint}{\DOTSI\mathop{\mathpalette\sumint@deco\relax}\!\int}
\newcommand{\sumint@deco}[2]{%
  \sbox\sumint@box{$\m@th#1\int$}%
  \rlap{\hbox to \wd\sumint@box{%
    \hfil$\m@th#1\vcenter{\hbox{\scalebox{\sumintscale}{$\m@th#1\sum$}}}$\hfil}}}
\makeatother

\begin{document}

\title{Neither Hermitian nor Markovian: memory and exceptional points in exact post-selected quantum dynamics}

\date{\today}

\author{Guglielmo Pellitteri}\email{guglielmo.pellitteri@sns.it}
\affiliation{Scuola Normale Superiore, I-56126 Pisa, Italy}

\author{Antonio D'Abbruzzo}
\affiliation{The Abdus Salam International Centre for Theoretical Physics, Strada Costiera 11, I-34151 Trieste, Italy}

\author{Vasco Cavina}
\affiliation{Scuola Normale Superiore, I-56126 Pisa, Italy}

\begin{abstract} 
    Non-Hermitian Hamiltonians naturally emerge when quantum dynamics is post-selected on the absence of quantum jumps. 
    In this work, we establish a framework for the analysis of post-selected quantum systems in the non-Markovian regime, based on the Schwinger--Keldysh contour formalism.
    We start by introducing a notion of divisibility of post-selected maps, together with a set of associated witnesses.
    We proceed to establish a fundamental selection rule for the contour-valued correlators of post-selected environments.
    For the case of Gaussian systems post-selected on the environmental vacuum, we derive an exact non-Hermitian master equation valid at arbitrarily strong coupling.
    We employ the latter to study the exact dynamics and signatures of non-Markovianity in a post-selected Caldeira--Leggett model. 
    Finally, we observe a time-dependent crossing of exceptional points in a dissipative dimer, driven exclusively by memory.
\end{abstract}

\maketitle


\begin{figure}[t]
  \centering
  \def\svgwidth{0.9\linewidth}%
  \setlength{\unitlength}{1pt}%
  \begin{picture}(0,0)
    \put(-10, 183){(a)}
    \put(10, 183){Unconditional evolution}
    \put(62, 162){$\cont_+(t)$}
    \put(133, 109){$\cont_-(t)$}
    \put(8, 136){$\rho(0)$}
    \put(155, 171){$\C^\drot$}
    \put(60, 98){$\C^\tord$}
    \put(77.5, 130){\color{red}$\C^> \!\neq 0$}
    \put(118, 142){\color{red}$\C^< \!\neq 0$}
    \put(-10, 80){(b)}
    \put(10, 80){Post-selected evolution}
    \put(62, 61){$\cont_+(t)$}
    \put(133, 7){$\cont_-(t)$}
    \put(8, 33){$\rho(0)$}
    \put(155, 70){$\C^\drot$}
    \put(60, -5){$\C^\tord$}
    \put(96, 33){\color{red}$\C^\gtrless \equiv 0$}
  \end{picture}%
  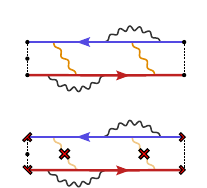
  \caption{Diagrammatic representation of (a) unconditional and (b) post-selected evolution of a quantum state on the Schwinger--Keldysh contour $\cont(t)$. Wavy lines represent environment correlators. In (a), the trace over the environment connects the forward and backward branches $\cont_{\mp}$ through $\C^\gtrless$. In (b), projections onto the environment vacuum (red wedges) detach the branches, so that $\C^\gtrless \equiv 0$ and only the time-ordered and anti-time-ordered correlators $\C^\tord$, $\C^\drot$ survive.}
  \label{fig:1}
\end{figure}


\sectiontitle{Introduction}---%
Non-Hermitian (NH) Hamiltonians have emerged as a powerful framework for describing open quantum systems with gain and loss, giving rise to striking phenomena such as exceptional points, enhanced sensitivity, and the skin effect~\cite{ashida2020nonhermitian, bergholtz2021exceptional, elganainy2018nonhermitian, moiseyev2011book, rotter2009nonhermitian, bender1998real, kato1995perturbation, heiss2012physics, miri2019exceptional, ozdemir2019parity}.
Such evolution is typically realized by post-selection: an open system described by a Gorini--Kossakowski--Sudarshan--Lindblad (GKSL) master equation~\cite{gorini1976classic, lindblad1976classic}, once conditioned on the absence of quantum jumps, evolves under an effective NH Hamiltonian~\cite{dalibard1992wave, plenio1998quantum, wiseman2009book, daley2014quantum, minganti2019quantum, lee2014heralded}.
This mechanism underlies most recent experiments in NH physics~\cite{miri2019exceptional, ozdemir2019parity, naghiloo2019quantum, wu2019observation, li2019observation}.
Its derivation, however, rests on the Born--Markov approximation and thus assumes a memoryless environment.

In the theory of open quantum systems, memory effects are captured by quantum non-Markovianity~\cite{Li2020Perspective, deVega2017review, Breuer2016Review, Chruscinski2022}, defined through the divisibility of dynamical maps into completely positive (CP) maps, i.e., CP-divisibility, or through the information backflow from the environment to the system~\cite{rivas2010entanglement, BLPpaper, Rivasetal2014, hall2014canonical}.
These notions are formulated for unconditional, trace-preserving maps, while post-selected dynamics is described by trace-nonincreasing (TNI) maps, followed by normalization by the selection probability.
Information-backflow criteria applied naively to normalized states therefore do not distinguish genuine environmental memory from the intrinsic nonlinearity of conditioning. Indeed, the distinguishability of normalized states can increase even under a time-independent, and hence memoryless, NH Hamiltonian~\cite{filippov2022trace}.

In this work, we address memory effects in post-selected quantum dynamics.
We first adopt a notion of non-Markovianity for post-selected evolutions, based on the divisibility of the dynamics into CP, TNI intermediate maps, which we call CP--TNI-divisibility~\cite{filippov2022trace}.
This definition paves the way for a precise formulation of the connection between revivals of the trace of the unnormalized state and memory effects discussed in earlier work~\cite{piilo2009open, luoma2012nonmarkovian, chiriaco2023diagrammatic}, and certifies memory effects in no-jump trajectories in which the environment is projected onto its vacuum.

We next develop a general description of post-selected dynamics by examining how post-selection acts on the environmental correlation functions. 
We find that the effect of post-selection on the environmental vacuum can be captured exactly, at all orders in the coupling, by a single constraint on the environmental correlation functions.
On the Schwinger--Keldysh contour~\cite{kamenev2011book, stefanucci2013book}, this takes the form of a selection rule, $\C^\gtrless \equiv 0$, which provides a simple diagrammatic recipe to obtain post-selected dynamics from unconditional ones [see Fig.~\ref{fig:1}].

Building on this rule, we derive an exact, time-local master equation for post-selected Gaussian systems~\cite{serafini2017quantum}, valid at strong coupling, in the form of a NH von Neumann equation whose time-dependent NH Hamiltonian encodes the full memory of the bath. It yields closed nonlinear equations for the displacement and the covariance matrix of the normalized state.

We illustrate our framework in two minimal models.
In a post-selected Caldeira--Leggett model~\cite{caldeira1983path, einsiedler2020nonmarkov}, the dynamics is CP--TNI-indivisible at all times.
In a dissipative dimer~\cite{minganti2019quantum}, instead, memory reshapes the spectrum of the NH Hamiltonian itself: the effective loss rates build up in time through the memory of the bath, and the spectrum is driven through an exceptional point (EP) at a finite time, at fixed system parameters.
Strikingly, unlike conventional EPs, which are reached or encircled by sweeping external parameters~\cite{dembowski2001experimental, doppler2016dynamically, xu2016topological, abbasi2022topological}, these \emph{time-local} EPs are crossed autonomously by the evolution, even while the dynamics remains CP--TNI-divisible.


\sectiontitle{Non-Markovianity of post-selected dynamics}---%
The textbook approach~\cite{breuer2007book} to define Markovianity of a CP dynamical map $\Phi_t$ consists in requiring CP-divisibility, meaning that for any $s \in [0, t]$ we can find a CP map $\Phi_{t,s}$ such that $\Phi_t = \Phi_{t, s} \circ \Phi_s$.
When $\Phi_t$ evolves under a time-local generator in quasi-GKSL form, this is equivalent to positive-semidefiniteness of the Kossakowski matrix at all times~\cite{gorini1976classic, lindblad1976classic, hall2014canonical, Megieretal2017, heinosaari2009semigroup, pellitteri2026controlling}.

NH dynamics is obtained by post-selecting a single Kraus operator $M_t$ of $\Phi_t$, which yields the CP, TNI map
\begin{equation}
\label{eq:postselected-map}
    \tilde\rho_t = \Lambda_t \tilde\rho_0 \coloneqq M_t \tilde\rho_0 M_t^\dagger,
    \qquad
    Q_t \coloneqq M_t^\dagger M_t \leq \1,
\end{equation}
for the unnormalized state $\tilde\rho_t$, whose trace $p_t\coloneqq\tr[\tilde\rho_t]$ is the selection probability; the normalized state $\rho_t = \tilde\rho_t/p_t$ then evolves nonlinearly.
In analogy to CP-divisibility, we give the following definition.
\begin{defn}[CP--TNI-divisibility]
\label{def:tni}
A family $\{\Lambda_t\}_{t}$ of CP, TNI maps is CP--TNI-divisible if, for every $s\leq t$, there exists a CP, TNI map $\Lambda_{t,s}$ such that $\Lambda_t = \Lambda_{t,s} \circ \Lambda_s$.
\end{defn}
If Definition~\ref{def:tni} holds, the post-selected evolution decomposes into a sequence of independent post-selections, each performed on a fresh environment. When post-selection is performed on the environmental ground state, as in this work, this links such a notion of CP--TNI-divisibility to non-Markovianity.
Indeed, in a memoryless environment, excitations emitted by the system are carried away and never return: finding the environment in its vacuum at time $t$ then implies that it was in its vacuum at all earlier times, and the post-selection factorizes in time.
A violation of CP--TNI-divisibility thus signals that excitations have been reabsorbed from the environment, i.e., memory.
For a generic post-selection outcome, instead, the final outcome does not fix the state of the environment at intermediate times, and TNI-indivisibility may arise from the conditioning alone.


\setlength{\tabcolsep}{7pt}
\begin{table}[t]
    \centering
    \begin{tabular}{lll}
        \toprule
         & Open systems & Post-selected \\
        \midrule
        Divisibility & $\Phi_t = \Phi_{t,s} \circ \Phi_s$ & $\Lambda_t = \Lambda_{t,s}\circ\Lambda_s$ \\[2pt]
        Generator & quasi-GKSL & $\tilde \H_t = \H_t - \frac{i}{2}\Gamma_t$\\[2pt]
        Criterion & $k(t) \geq 0$ & $\Gamma_t \geq 0$ \\[2pt]
        Witness & $D[\rho_t\|\sigma_t]$ & $p_t = \tr \tilde \rho_t$\\
        \bottomrule
    \end{tabular}
    \caption{CP-divisibility of open dynamics~\cite{rivas2010entanglement, pellitteri2026controlling} vs CP--TNI-divisibility of post-selected dynamics. Here, $k(t)$ is the Kossakowski matrix and $D[\rho\|\sigma]$ represents any contractive distinguishability measure.}
    \label{tab:parallel}
\end{table}

The Kraus operator typically obeys $\dot M_t = -i\tilde\H_tM_t$, with $M_0 = \1$ and NH Hamiltonian
\begin{equation}
\label{eq:Heff}
    \tilde \H_t = \H_t - \frac{i}{2}\Gamma_t,
\end{equation}
where $\H_t$ and the loss operator $\Gamma_t$ are its Hermitian and anti-Hermitian parts, so that $\dot{\tilde\rho}_t = -i[\H_t,\tilde\rho_t] - \frac{1}{2}\{\Gamma_t,\tilde\rho_t\}$.
We can now state a NH analogue of the GKSL condition for CP-divisibility.
\begin{theorem}[Condition for CP--TNI-divisibility]
\label{thm:tni}
    The post-selected dynamics $\Lambda_t\op = M_t\op M_t^\dagger$, with $\dot M_t = -i\tilde\H_tM_t$, is CP--TNI-divisible if and only if the loss operator is positive semidefinite at all times, i.e., $\Gamma_t\coloneqq i(\tilde\H_t - \tilde\H_t^\dagger)\geq 0$ for all $t\geq 0$.
\end{theorem}
The proof, with the technical assumptions needed for unbounded generators, is given in App.~\ref{sm:tni}; a closely related characterization appears in the study of excitation-damping channels~\cite{lonigro2023excitation}.
We stress that Theorem~\ref{thm:tni} concerns the unnormalized map $\Lambda_t$. A shift $\tilde\H_t\to\tilde\H_t + ic(t)\1$, with $c(t)$ real, leaves the normalized state $\rho_t$ unchanged, but rescales $\Lambda_t$ and the selection probability $p_t$, which is an observable, and shifts $\Gamma_t$ by $-2c(t)\1$; it is thus not a symmetry of the post-selected dynamics, whose Kraus operator $M_t$ is fixed by the microscopic post-selection.

Due to Theorem~\ref{thm:tni}, the loss operator $\Gamma_t$ plays, for NH dynamics, the role of the Kossakowski matrix.
For instance, the no-jump post-selection of a quasi-GKSL dynamics with canonical rates $k_\ell(t)\geq 0$ and Lindblad operators $L_\ell(t)$ has $\Gamma_t = \sum_\ell k_\ell(t)L_\ell^\dagger(t)L_\ell(t)\geq 0$, and is therefore CP--TNI-divisible.
Theorem~\ref{thm:tni} also yields two witnesses of TNI-indivisibility.
First, since $\dot p_t = -\tr[\Gamma_t\tilde\rho_t]$, a revival of the selection probability, $\dot p_t > 0$, implies $\Gamma_t\ngeq 0$, in close analogy with the Breuer--Laine--Piilo (BLP) witness of information backflow~\cite{BLPpaper}.
Second, if $\tilde\H_t\ket{\phi} = E_t\ket{\phi}$, then $\Im E_t = -\frac{1}{2}\bra{\phi}\Gamma_t\ket{\phi}/\langle\phi|\phi\rangle$, so that
\begin{equation}
\label{eq:spectral-witness}
    \exists\, E_t\in{\rm spec}\,\tilde\H_t\ \ {\rm s.t.}\ \ \Im E_t > 0 \implies \Gamma_t\ngeq 0,
\end{equation}
i.e., population gain in the level $\Re E_t$ witnesses TNI-indivisibility.
This witness is only sufficient: eigenvalues probe $\Gamma_t$ only along the eigenvectors of $\tilde\H_t$, so if $\tilde\H_t$ is not normal, $\Gamma_t$ can be negative along other directions even when the whole spectrum lies in the lower half-plane.
The two notions of divisibility are compared in Tab.~\ref{tab:parallel}.


\sectiontitle{Post-selected correlations on the contour}---%
Consider a system coupled to an environment according to the usual Hamiltonian decomposition $\H = \H_S + \H_E + \V$ with $\V = \sum_\mu A_\mu\otimes B_\mu$.
We choose to perform post-selection by projecting the total state $\rho_{SE}$ onto the ground state of the environment at times $0$ and $t$.
In interaction picture, this yields a map in the form~\eqref{eq:postselected-map} with Kraus operator~$M_t = \vev{\U(t, 0)}$, where~$\U(t, 0) \coloneqq \tord \exp[-i\int_0^t\d \tau\, \V(\tau)]$ and~$\vev{\op}\coloneqq{}_E\bra{0}\op\ket{0}_E$ is the projection onto the environment ground state.
The unnormalized state of the system is therefore
\begin{equation}
\label{eq:factorization}
    \tilde\rho_t = \vev{\U(t, 0)} \tilde\rho_0 \vev{\U^\dagger(t, 0)}
\end{equation}
with $\tilde\rho_0 = \vev{\rho_{SE}(0)}$.

The above structure becomes transparent on the Schwinger--Keldysh contour $\cont(t)$~\cite{kamenev2011book, stefanucci2013book, cavina2023convenient}, depicted in Fig.~\ref{fig:1}.
For unconditional evolution, the forward ($0\to t$) and backward ($t \to 0$) branches are connected through the trace on the environment~\cite{d2025exact, cavina2025unifying}, giving rise to two-point correlators at times living on different branches.

Upon post-selection, instead, direct inspection of Eq.~\eqref{eq:factorization} tells us that the branches are \emph{detached}, establishing a fundamental selection rule: the greater and lesser components of the contour-ordered environment Green's function (GF) $\C_{\mu\nu}(z,w) = \vev{\tord_{\!\cont}[B_\mu(z)B_\nu(w)]}$ vanish identically, $\C^\gtrless \equiv 0$.
It is known that such components generate the ``sandwich'' terms $A_\nu \rho A_\mu$ in the unconditional master equation~\cite{d2025exact}, which can be seen as the non-Markovian counterparts of quantum jumps.
Post-selection erases them, in formal analogy with the removal of jump terms from a GKSL generator. 
This general selection rule is illustrated in Fig.~\ref{fig:1}, and can be applied directly to the calculation of observable expectation values at any order in the coupling, as illustrated in App.~\ref{sm:diagrams}.

These principles are best illustrated at lowest order in the coupling. For a factorized initial state with the environment in its vacuum, the unnormalized post-selected state obeys, in Schr\"odinger picture, the post-selected time-local Redfield equation
\begin{equation}
\label{eq:redfield}
    \dot{\tilde\rho}_t = -i\bigl[\H_S,\tilde\rho_t\bigr] + \D_t\tilde\rho_t~,
\end{equation}
with the modified dissipator
\begin{equation}
\label{eq:dissipator}
\begin{split}
    \D_t \op = -\sum_{\mu,\nu}\int_0^t\d\tau\,\bigl[
    & \C^\tord_{\mu\nu}(t,\tau)\,A_\mu(0) A_\nu(\tau-t) \op \\[-10pt]
    & \mkern-20mu +  \C^\drot_{\mu\nu}(t,\tau)\,\op A_\nu(\tau-t)A_\mu(0) \\
    & \mkern-20mu -\cancel{\C^<_{\mu\nu}(t,\tau)\,A_\mu(0) \op A_\nu(\tau-t)} \\
    & \mkern-20mu -\cancel{\C^>_{\mu\nu}(t,\tau)\,A_\nu(\tau-t)\op A_\mu(0)}\bigr]~.
\end{split}
\end{equation}
In the latter, each correlator is labeled by its contour component, with $\C^>_{\mu\nu}(t,\tau) = \C^\tord_{\mu\nu}(t,\tau) = \chi_{\mu\nu}(t-\tau)$ in terms of the bath correlation function $\chi_{\mu\nu}(s)\coloneqq\vev{B_\mu(s)B_\nu(0)}$, and we struck out from the standard Redfield dissipator~\cite{breuer2007book} the cross-branch terms erased by post-selection, as represented in Fig.~\ref{fig:1}. Equation~\eqref{eq:redfield}, formally derived from a second-order expansion of Eq.~\eqref{eq:factorization}, can be rewritten as a NH von Neumann equation, i.e.,
\begin{equation}
\label{eq:NH-redfield}
    \dot{\tilde\rho}_t = -i\bigl[\tilde\H_t\tilde\rho_t - \tilde\rho_t\tilde\H_t^\dagger\bigr]~,
\end{equation}
with the NH Hamiltonian
\begin{equation}
\label{eq:Heff-redfield}
    \tilde\H_t = \H_S-i\sum_{\mu,\nu}\int_0^t\d\tau\,\chi_{\mu\nu}(t-\tau)\,A_\mu(0)A_\nu(\tau-t)~.
\end{equation}
Equation~\eqref{eq:NH-redfield} is a NH Redfield equation: with the cross-branch terms gone, the trace is no longer conserved, and the memory of the environment enters only through the time-ordered correlator.


\sectiontitle{Exact non-Hermitian Gaussian dynamics}---%
For open Gaussian systems, the post-selected evolution can be described exactly by means of a time-local master equation. Under the Gaussian hypothesis ($\H_S$, $\H_E$ quadratic and $\V$ bilinear in ladder operators), the derivation of the Gaussian master equation (GME) of Ref.~\cite{d2025exact} can be repeated on the detached contour (see App.~\ref{sm:derivation}). For simplicity, we focus here on bosonic systems; the fermionic case can be treated similarly with minimal modifications, yielding the same master equation.
In Schr\"odinger picture, the result is formally analogous to the NH Redfield equation~\eqref{eq:NH-redfield}, but with an exact NH Hamiltonian:
\begin{align}
\label{eq:NH-GME}
    \dot{\tilde\rho}_t& = -i\bigl[\tilde\H_t\tilde\rho_t - \tilde\rho_t\tilde\H_t^\dagger\bigr]~,\\
\label{eq:NH-hamiltonian}
    \tilde \H_t &= \H_S - i\sum_{\mu,\nu}\int_0^t\d\tau\,\G^\tord_{\mu\nu}(t,\tau)A_\mu(0) A_\nu(\tau-t)~.
\end{align}
We refer to this equation as the non-Hermitian GME (NH-GME). To the best of our knowledge, this equation is the first instance of a microscopically derived NH master equation valid for arbitrarily strong coupling. Remarkably, such an equation does not need to be derived from scratch, but can be immediately inferred from the GME of Ref.~\cite{d2025exact} by imposing the selection rule $\C^\gtrless \overset{!}{\equiv}0$, which in turn implies $\G^\gtrless \equiv 0$. Equation~\eqref{eq:NH-GME} must be supplemented by the initial condition $\tilde\rho_0 = \vev{\rho_{SE}(0)}$, which is immediate for an initially factorized state. In the presence of initial system--environment correlations, $\tilde\rho_0$ can instead be obtained by extending Eq.~\eqref{eq:NH-GME} to the imaginary-time branch of the Schwinger--Keldysh contour (see App.~\ref{sm:derivation}).

The dressed GF $\G(t, \tau)$ is nonzero only for pairs $t, \tau$ defined on the same branch of the Schwinger--Keldysh contour, and its time-ordered component solves the physical-time Dyson equation
\begin{equation}
\label{eq:dyson}
    \G^\tord = \C^\tord + \G^\tord \star \Sigma^\tord \star \C^\tord,
\end{equation}
where $[f \star g \star h](t,\tau) \coloneqq \iint_{[0,t]^2}\d u\,\d v\, f(t,u)g(u,v)h(v,\tau)$ and $\Sigma^\tord_{\mu\nu}(u,v) = \theta(v-u)[A_\mu(u-v),A_\nu(0)]$  is the system's self-energy, a matrix of $c$-numbers since the $A_\mu$ are linear in the ladder operators.
Note that Eq.~\eqref{eq:NH-GME} is exact at arbitrary coupling strength, with memory effects captured by the kernel $\G^\tord$.
At lowest order in the coupling, $\G^\tord\to\C^\tord$ and it reduces to the NH Redfield equation~\eqref{eq:NH-redfield} for Gaussian states.

Due to the Gaussian hypothesis, $\tilde \H_t$ is bilinear in the quadratures $\bm{r} = (x_1, p_1, \ldots, x_n, p_n)^T$, satisfying the commutation relation $[r_i, r_j] = i \Omega_{ij}$, with $\Omega = \bigoplus_{k=1}^n i \sigma_y$, and thus the map $\Lambda_t$ is Gaussian-preserving. Therefore, for Gaussian initial states, the dynamics is fully determined by that of the displacement $\bar{\bm r} = \tr[\bm{r} \rho_t]$ and of the covariance matrix $\sigma_{ij} = \tr[\{r_i-\bar r_i, r_j-\bar r_j\}\rho_t]$. In terms of the quadratures, we can write $A_\mu (s) = \sum_j \mathcal{A}_{\mu j}(s) r_j$ and $\H_S = \frac{1}{2} \bm{r}^T h \bm{r}$.
After defining the memory integral
\begin{equation}
\label{eq:M-matrix}
    \M_t\coloneqq\int_0^t\d\tau\,\AA^T(0)\,\G^\tord(t,\tau)\,\AA(\tau-t)
\end{equation}
and comparing Eq.~\eqref{eq:NH-hamiltonian} with Eq.~\eqref{eq:Heff}, one can easily see that $\H_t = \frac{1}{2} \bm{r}^T (h + \lambda_t) \bm{r}$ and $\Gamma_t = \bm{r}^T \gamma_t \bm{r} + \gamma_t^{(0)}$, with Lamb shift $\lambda_t \coloneqq \Im[\mathcal{M}_t + \mathcal{M}_t^T]$, loss matrix $\gamma_t \coloneqq \Re[\mathcal{M}_t + \mathcal{M}_t^T]$, and base loss level $\gamma_t^{(0)} \coloneqq \frac{1}{2} \tr \{\Omega \Im[\mathcal{M}_t + \mathcal{M}_t^\dagger]\}$.
Since $\Gamma_t$ is quadratic, its positivity reduces to a condition on finite-dimensional matrices: by Williamson's theorem~\cite{williamson1936algebraic, serafini2017quantum}, the dynamics is CP--TNI-divisible if and only if
\begin{equation}
\label{eq:gaussian-criterion}
    \gamma_t\geq 0
    \quad {\rm and} \quad
    \gamma_t^{(0)} + \sum_k\nu_k(t)\geq 0
    \quad \forall t\geq 0,
\end{equation}
where $\nu_k(t)$ are the symplectic eigenvalues of $\gamma_t$ [see App.~\ref{sm:quadratic}]. In particular, an indefinite loss matrix $\gamma_t \ngeq 0$ is sufficient for TNI-indivisibility.

The displacement and covariance of the normalized conditional state obey (App.~\ref{sm:quadratic})
\begin{align}
\label{eq:drift}
    \frac{\d \bar{\bm r}}{\d t} &= \bigl[\J_t - \sigma\gamma_t\bigr]\bar{\bm r}, \\
\label{eq:riccati}
    \frac{\d\sigma}{\d t} &= \J_t \sigma + \sigma\J_t^T - \sigma\gamma_t\sigma - \Omega\gamma_t\Omega,
\end{align}
with $\J_t \coloneqq \Omega(h+\lambda_t)$, while the selection probability obeys
\begin{equation}
\label{eq:probability}
    \frac{\d\ln p_t}{\d t} = -\ev{\Gamma_t} = -\frac{1}{2}\tr[\gamma_t \sigma] - \bar{\bm r}^T\gamma_t \bar{\bm r} - \gamma^{(0)}_{t}.
\end{equation}
The Riccati equation~\eqref{eq:riccati} does not involve $\bar{\bm r}$ and can be solved self-consistently. Compared to the standard Lyapunov equation~\cite{serafini2017quantum, pellitteri2026controlling} for unconditional evolution, post-selection introduces the nonlinear term $-\sigma\gamma_t\sigma$. Analogous equations hold for Markovian NH dynamics~\cite{graefe2011wave}; here, the memory of the environment is fully encoded into the time dependence of the coefficients.


\begin{figure}[t]
    \centering
    \begin{overpic}[width=\linewidth]{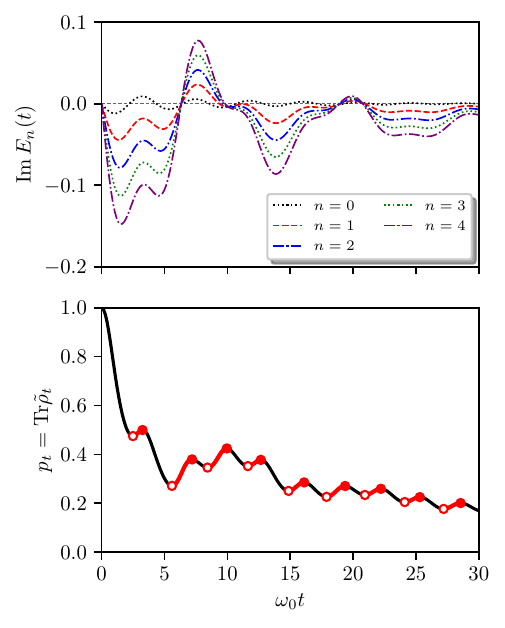}
        \put(2,96){(a)}
        \put(2,50){(b)}
    \end{overpic}
    \caption{Witnesses of CP--TNI-indivisibility for the post-selected Caldeira--Leggett model. Parameters are in App.~\ref{sm:toys}. (a) Imaginary part of the instantaneous eigenvalues $E_n(t)$ of $\tilde\H_t$, showing windows in which $\Im E_n(t) > 0$.
    (b) Selection probability $p_t = \tr \tilde \rho_t$ for an initial squeezed coherent state. Revivals of $p_t$ (highlighted in red, with local maxima (minima) as full (open) red circles) are a sufficient condition for TNI-indivisibility.}
    \label{fig:2}
\end{figure}


\sectiontitle{Post-selected Caldeira--Leggett model}---%
We now illustrate a toy model showcasing TNI-indivisibility: the post-selected Caldeira--Leggett model~\cite{caldeira1983path, leggett1987dynamics}, with Hamiltonian $\H_S = \frac{1}{2}(p^2+x^2)$, coupled through $\V = x\otimes X$ to a bosonic bath characterized by a Lorentzian spectral density peaked at $\omega_L = 1/2$ (in units of the free oscillator frequency).
The memory integral $\M_t$ in Eq.~\eqref{eq:M-matrix} has a single nonzero row, whence $\gamma_{pp}\equiv 0$ while $\gamma_{xp}\neq 0$.
Thus $\det\gamma_t < 0$ for all $t>0$, i.e., $\gamma_t$ is indefinite, and by Eq.~\eqref{eq:gaussian-criterion} the dynamics is ``eternally'' CP--TNI-indivisible, in analogy with the eternal non-Markovianity of the unconditional dynamics~\cite{Ferialdi2017, einsiedler2020nonmarkov, pellitteri2026controlling}.
The other two witnesses discussed in this work are displayed in Fig.~\ref{fig:2}.
The lowest-lying eigenvalues of $\tilde \H_t$ acquire positive imaginary parts in specific time windows, in which all excited levels of $\tilde \H_t$ experience gain [Fig.~\ref{fig:2}(a)]; the selection probability displays revivals on top of an overall decay [Fig.~\ref{fig:2}(b)], signaling excitations flowing back from the environment into the system.


\begin{figure}[t]
    \centering
    \begin{overpic}[width=\linewidth]{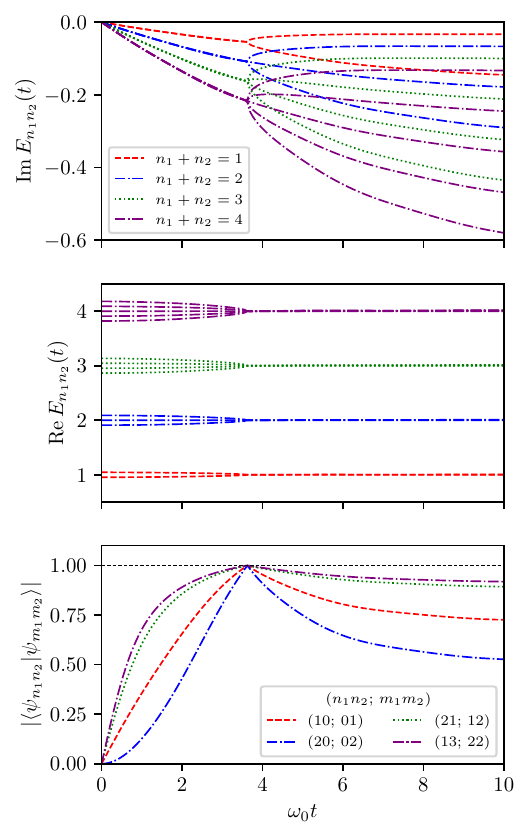}
        \put(1,97){(a)}
        \put(1,65){(b)}
        \put(1,34){(c)}
    \end{overpic}
    \caption{Time-local EP in the dissipative dimer. (a) Imaginary and (b) real parts of the eigenvalues of $\tilde \H_t$, parameterized as $E_{n_1n_2}(t) = n_1\varepsilon_+(t) + n_2\varepsilon_-(t)$, for $n_1+n_2 = 1,\dots,4$ (colors). (c) Overlaps between eigenvectors in each excitation-number sector. At $\omega_0 t^\star\simeq 3.62$, eigenvalues and eigenvectors coalesce. Parameters are in App.~\ref{sm:toys}.}
    \label{fig:3}
\end{figure}


\sectiontitle{Time-local exceptional points}---%
As another example, consider two modes coupled by a beam splitter, meaning $\H_S = \omega_0(\ad{}\a{}+\bd{}\b{}) + g(\ad{}\b{}+\bd{}\a{})$, each coupled to its own bath through some number-conserving potential~$\V = \sum_{n} \bigl(k_{1,n} \ad{} c_{1, n} + k_{2,n} \bd{} c_{2, n} \bigr) + \hc$
The NH Hamiltonian reads $\tilde \H_t = \bm\alpha^\dagger \tilde h_t\bm\alpha$, where $\bm\alpha = (a,b)^T$ and $\tilde h_t$ is a $2 \times 2$ matrix with eigenvalues $\varepsilon_\pm (t)$ that generate the whole spectrum.
In the Markovian limit, $\tilde h$ represents the passive-$\mathcal{PT}$ dimer, with constant loss rates $\gamma_{a,b}$ and an EP at $|\gamma_a-\gamma_b| = 4g$~\cite{elganainy2018nonhermitian, ozdemir2019parity, minganti2019quantum}.
In the exact dynamics, instead, the effective rates are built up in time by the memory integral $\M_t$ of Eq.~\eqref{eq:M-matrix}. 
For strongly asymmetric system--bath couplings [see App.~\ref{sm:toys}], the spectrum starts with a real splitting $\simeq 2g$ and is dynamically driven through an EP at $t^\star$, beyond which the real parts coincide and the imaginary parts split [Fig.~\ref{fig:3}]; at $t = t^\star$, the eigenvectors coalesce in every excitation-number sector. 
The crossing time $t^\star$ is set by the spectral densities of the baths, rather than by the parameters of the system. Reservoir engineering~\cite{poyatos1996quantum} could thus offer a route to EPs that requires no time-dependent control of the system.


\sectiontitle{Conclusions}---We introduced CP--TNI-divisibility as a notion of Markovianity for post-selected evolutions, equivalent to the positivity of a time-local loss operator and linked to non-Markovianity when post-selecting on the environmental ground state.
We then showed that such a post-selection detaches the branches of the Schwinger--Keldysh contour, so that $\C^\gtrless \equiv 0$ exactly, and used this selection rule to derive the NH-GME~\eqref{eq:NH-GME}, an exact NH master equation for Gaussian systems at strong coupling.
Applied to minimal models, our framework revealed eternal CP--TNI-indivisibility in a post-selected Caldeira--Leggett model, and EPs crossed autonomously in time in a dissipative dimer, even within CP--TNI-divisible dynamics.

Our results open new perspectives on the interplay between non-Hermitian physics and non-Markovianity.
Since the selection rule does not rely on Gaussianity, it can be combined with diagrammatic or numerical methods to address interacting systems and non-Gaussian environments, while post-selection on outcomes other than the vacuum could connect our framework to full counting statistics and non-Markovian quantum trajectories.
More broadly, our results point to the environment itself as a resource for NH physics.
Since memory effects are fixed by the spectral density, reservoir engineering in structured photonic or circuit-QED environments could place and control EPs without time-dependent driving, with possible applications ranging from EP-based sensing to the thermodynamics of post-selected processes.


\sectiontitle{Acknowledgments}---We thank Donato Farina for useful discussions.
AD acknowledges support from the European Union (ERC RAVE, Grant ID: 101053159).


\sectiontitle{AI use disclosure}---The authors acknowledge the use of LLMs (Claude by Anthropic) for coding, drafting and copyediting, literature checks, and help in formalizing and checking some derivations. The research was conceived and carried out by the authors, who verified all AI-assisted content and assume full responsibility for this work.

\bibliography{bibliography}
%


\appendix
\onecolumngrid

\setcounter{secnumdepth}{2} 
\setcounter{equation}{0}
\setcounter{figure}{0}
\setcounter{table}{0} 

\renewcommand{\thesection}{\Alph{section}}
\renewcommand{\thesubsection}{\thesection.\arabic{subsection}}
\renewcommand{\theequation}{\thesection\arabic{equation}}
\renewcommand{\thefigure}{\thesection\arabic{figure}}
\renewcommand{\theHfigure}{A.\thefigure}
\renewcommand{\thetable}{\thesection\arabic{table}}
\renewcommand{\theHtable}{A.\thetable}
\counterwithin*{figure}{section}
\counterwithin*{table}{section}
\renewcommand{\theHequation}{A.\theequation}

\section{CP--TNI-divisibility}
\label{sm:tni}
%
In this appendix, we prove Theorem~\ref{thm:tni}. For simplicity, we take $M_t$ invertible; the general case follows from Douglas' lemma~\cite{douglas1966majorization}. For bosonic systems, $\tilde\H_t$ and $\Gamma_t$ are unbounded, and inequalities involving them are meant for expectation values on physical states.

\begin{proof}[Proof of Theorem~\ref{thm:tni}]
First, CP--TNI-divisibility is equivalent to $Q_t$ being nonincreasing, i.e., $Q_t\leq Q_s$ for $t\geq s$. Indeed, if $\Lambda_t = \Lambda_{t,s}\circ\Lambda_s$ with $\Lambda_{t,s}$ TNI, then $\tr[Q_t\rho] = \tr[\Lambda_t\rho]\leq\tr[\Lambda_s\rho] = \tr[Q_s\rho]$ for any state $\rho$. Conversely, the only candidate for the intermediate map is $\Lambda_{t,s}X = V_{t,s}XV_{t,s}^\dagger$, with $V_{t,s} = M_tM_s^{-1}$. This map is always CP, and it is TNI if and only if $V_{t,s}^\dagger V_{t,s} = (M_s^{-1})^\dagger Q_t M_s^{-1}\leq\1$, i.e., $Q_t\leq Q_s$. Second, differentiating $Q_t = M_t^\dagger M_t$ with $\dot M_t = -i\tilde\H_tM_t$ gives
\begin{equation}
\label{sm-eq:Qdot}
    \dot Q_t = -M_t^\dagger\Gamma_tM_t~,
\end{equation}
so that $Q_t$ is nonincreasing if and only if $\Gamma_t\geq 0$ at all times.
\end{proof}

\section{From unconditional to post-selected averages}
\label{sm:diagrams}

\begin{figure}[t]
    \centering
    \begin{overpic}[width=0.7\linewidth]{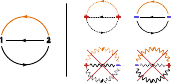}
        \put(-5,45){(a)}
        \put(43,45){(b)}
        \put(52, 47){$\drot$}
        \put(62, 40){$\drot$}
        \put(64, 27.5){$\drot$}
        \put(82, 47){$\tord$}
        \put(92, 40){$\tord$}
        \put(94, 27.5){$\tord$}
        \put(55, 21){$<$}
        \put(64, 12.){$>$}
        \put(64, -0.5){$<$}
        \put(85, 21){$>$}
        \put(94, 12){$<$}
        \put(93, -1){$>$}
    \end{overpic}
    \caption{(a) An example of a Feynman diagram contributing to the perturbative expansion of an expectation value such as that in Eq.~\eqref{sm-eq:average}, for the case of boson--fermion interaction~\cite{stefanucci2013book, cavina2023convenient}. Black (orange) lines denote fermionic (bosonic) free correlators. (b) How different Keldysh components of the free environment correlators contribute to diagram (a). Post-selection erases any contributions containing the greater or lesser correlators $\C^{\gtrless}$ (struck out in red), as can be seen by direct inspection of Eq.~\eqref{sm-eq:factorized-correlator}.}
    \label{sm-fig:diagrams}
\end{figure}

In this appendix, we show how post-selection acts on the perturbative expansion of the average of a generic system observable $O$, following Ref.~\cite{cavina2023convenient}. For simplicity, we consider a factorized initial state; correlated initial states are treated in App.~\ref{sm:derivation}. In interaction picture, post-selection maps the unconditional average into the normalized post-selected one as
\begin{equation}
\label{sm-eq:average}
    \ev{O}(t) = \tr\Bigl[\U(t,0)\bigl(\rho_S\otimes\ket{0}\bra{0}_E\bigr)\U^\dagger(t,0)\, O\Bigr] \to \frac{\tr \Bigl[\vev{\U(t,0)}\rho_S\vev{\U^\dagger(t,0) }O\Bigr]}{\tr \Bigl[\vev{\U(t,0)}\rho_S\vev{\U^\dagger(t,0) }\Bigr]}~.
\end{equation}
On the Schwinger--Keldysh contour $\cont(t)$, with $O$ placed at its extreme $t$, the unconditional average admits the perturbative expansion
\begin{equation}
\label{sm-eq:average-series}
    \ev{O}(t) = \sum_{n=0}^\infty\frac{(-i)^n}{n!}\sumint_{\cont(t)}\d^n\bm z\;
    \tr_S\Bigl\{\tord_{\!\cont}\bigl[A_1\cdots A_n\,O(t)\bigr]\rho_S\Bigr\}\,
    \vev{\tord_{\!\cont}\bigl[B_1\cdots B_n\bigr]}~,
\end{equation}
where we adopted the shorthand notation $A_k = A_{\mu_k}(z_k)$, $B_k = B_{\mu_k}(z_k)$, and summation over all $\mu_k$s is implied. The numerator of the post-selected average has the same expansion, the only difference lying in the environment correlator. Indeed, the projections $\ket{0}\bra{0}_E$ in Eq.~\eqref{sm-eq:average} factorize it into independent averages on the two branches, i.e.,
\begin{equation}
\label{sm-eq:factorized-correlator}
    \vev{\tord_{\!\cont}\bigl[B_1\cdots B_n\bigr]} \to \vev{\drot\bigl[\textstyle\prod_{z_k\in\cont_+}B_k\bigr]}\,\vev{\tord\bigl[\textstyle\prod_{z_k\in\cont_-}B_k\bigr]}~,
\end{equation}
while the denominator follows by setting $O = \1$. By Wick's theorem, the left-hand side of Eq.~\eqref{sm-eq:factorized-correlator} decomposes into products of the contour-ordered GF $\C_{ij}$, with time-ordered ($\C^\tord$) and anti-time-ordered ($\C^\drot$) components within each branch, and greater and lesser ($\C^\gtrless$) components connecting the two branches [Fig.~\ref{fig:1}(a)]. On the right-hand side, instead, no contraction can connect the two branches, and $\C_{ij}$ is replaced by the detached correlator of Eq.~\eqref{sm-eq:detached-C}. The post-selected average is thus obtained from the unconditional one by excluding all Feynman diagrams containing at least one line $\C^\gtrless$ [Fig.~\ref{fig:1}(b)], order by order in $\V$. An example of such diagrams is given in Fig.~\ref{sm-fig:diagrams}. Since this holds for every observable and at all orders, it carries over to the resummed series: the dressed GF satisfies $\G^\gtrless\equiv0$, and the NH-GME follows from the GME of Ref.~\cite{d2025exact} by dropping all terms involving $\G^\gtrless$.

\section{Derivation of the NH-GME}
\label{sm:derivation}
\begin{figure}[t]
    \begin{minipage}[b]{0.45\linewidth}
        \def\svgwidth{\linewidth}
        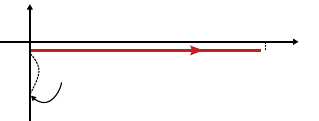        \setlength{\unitlength}{\linewidth}%
        \begin{picture}(0,0)
            \put(-1.02,0.33){(a)}
            \put(-0.94,0.26){$0$}
            \put(-1.0,0.06){$-i\beta$}
            \put(-1.06,0.14){$\cont_M(\beta)$}
            \put(-0.80,0.13){$e^{-\beta \H_S}$}
        \end{picture}
    \end{minipage} \quad
    \begin{minipage}[b]{0.45\linewidth}
        \def\svgwidth{\linewidth}
        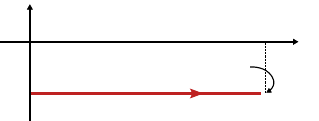        \setlength{\unitlength}{\linewidth}%
        \begin{picture}(0,0)
            \put(-1.02,0.33){(b)}
            \put(-0.94,0.26){$0$}
            \put(-1.0,0.06){$-i\beta$}
            \put(-1.06,0.14){$\cont_M(\beta)$}
            \put(-0.335,0.14){$e^{-\beta \H_S}$}
        \end{picture}
    \end{minipage}
    \caption{Two possible choices of the Schwinger--Keldysh contour for post-selected dynamics with initial correlations between system and environment. The projections $\ket{0}\bra{0}_E$ on the environment vacuum (red wedges) detach the forward ($\cont_-(t)$), backward ($\cont_+(t)$) and Matsubara ($\cont_M(\beta)$) branches, so that environmental correlations only connect times on the same branch. (a) Discontinuous contour $\cont(t)$, with $\cont_\pm(t)$ on the real axis and the system thermal state $e^{-\beta\H_S}$ at $z=-i\beta$ ($\cont_-(t)$ is detached from the real axis for visualization purposes). (b) Continuous contour $\cont'(t)$, with complex branch $\cont'_-(t) = [-i\beta, t-i\beta]$ and $e^{-\beta\H_S}$ at $z = t-i\beta$. The Matsubara branch is only needed for initially correlated states; for initially uncorrelated states, the Matsubara branch disappears and we have $\cont(t) \equiv \cont'(t)$.}
    \label{sm-fig:1}
\end{figure}

%
In this appendix, we give a detailed formal derivation of the NH-GME~\eqref{eq:NH-GME}, allowing for initial correlations between system and environment. Before starting, we recall the definition of the total system--environment Hamiltonian,
\begin{equation}
    \H = \H_0 + \V~,\qquad \H_0 \coloneqq \H_S \otimes \1_E + \1_S \otimes \H_E~,\qquad \V = \sum_{\mu} A_\mu \otimes B_\mu~,
\end{equation}
and of the interaction-picture propagator
\begin{equation}
    \U(t, 0) = \tord\exp \biggl[-i \int_{0}^t\d \tau\,\V(\tau)\biggr]~,
\end{equation}
with $\V(\tau)$ defined in Eq.~\eqref{sm-eq:Vtau} below. Let us start from the post-selected, unnormalized state of the system (in interaction picture):
\begin{equation}
    \begin{split}
        \tilde \varrho_t
            & = \vev{\U(t, 0) } \vev{\rho_{SE}(0) } \vev{\U^\dagger(t, 0)}\\
            & =\vev{\U(t, 0)} \tilde \varrho_0\vev{\U^\dagger(t, 0)} \\
            & = \vev{\tord \exp\biggl[-i\int_0^t \d\tau \,\V(\tau)\biggr]} \tilde \varrho_0\vev{\drot \exp\biggl[+i\int_0^t \d\tau \,\V(\tau)\biggr]}  ~,
    \end{split}
\end{equation}
where $\vev{\op} \coloneqq {}_E\bra{0} {\op} \ket{0}_E$ and $\varrho_{SE}(t) = \U_0^\dagger(t, 0) \rho_{SE}(t) \U_0(t, 0)$, with $\U_0(t,0) = e^{-i\H_0t}$, so that $\varrho_{SE}(0) = \rho_{SE}(0)$, and we defined
\begin{equation}
\label{sm-eq:Vtau}
    \V(\tau) \coloneqq \U_0^\dagger(\tau, 0)\, \V\, \U_0(\tau, 0) = e^{i\H_0 \tau} \V e^{-i\H_0\tau}~.
\end{equation}
Let us now consider the system and environment to be initially at equilibrium, i.e.,
\begin{equation}
    \rho_{SE}(0) = \frac{e^{-\beta \H}}{\tr \bigl[e^{-\beta \H}\bigr]}~,
\end{equation}
for some inverse temperature $\beta >0 $, where we assumed $\H$ to be time-independent for simplicity. Dropping the normalization $\tr[e^{-\beta\H}]$, the reduced, unnormalized initial system state is thus
\begin{equation}
    \tilde \varrho_0 = \vev{e^{-\beta \H}}~.
\end{equation}
Let us define $W(\beta) = e^{\beta \H_0} e^{-\beta \H}$, and differentiate. This produces
\begin{equation}
    \begin{split}
        \frac{\d W(\beta)}{\d \beta}
            &  =  \H_0 e^{\beta \H_0} e^{-\beta \H} - e^{\beta \H_0} \H e^{-\beta \H}\\
            & = e^{\beta \H_0} \H_0 e^{-\beta \H} - e^{\beta \H_0} \H e^{-\beta \H}\\
             & = e^{\beta \H_0} \bigl[\H_0 - \H\bigr] e^{-\beta \H_0} e^{\beta \H_0} e^{-\beta \H}\\
             & = - \V(-i\beta) W(\beta)~,
    \end{split}
\end{equation}
with $\V(\tau)$ defined in Eq.~\eqref{sm-eq:Vtau}. Such an ODE, with $W(0) = \1$, is solved by
\begin{equation}
    W(\beta) = \tord_{\!\downarrow} \exp\left[-\int_0^\beta \d \beta' \,\V(-i\beta')\right] = \tord_{\!\downarrow}  \exp\left[-i\int_0^{-i\beta} \d \tau \,\V(\tau)\right]~,
\end{equation}
where the time-ordering $\tord_{\!\downarrow}$ is simply extended to purely imaginary times, putting on the right operators evaluated at imaginary times closer to $\tau = 0$---i.e., ordering from $\tau = 0$ to $\tau = -i\beta$. This procedure yields
\begin{equation}
    e^{-\beta \H} = e^{-\beta \H_0}  \tord_{\!\downarrow}  \exp\biggl[-i\int_0^{-i\beta} \d \tau \,\V(\tau)\biggr]~.
\end{equation}
Now, we sandwich with the ground state of the environment: we see that
\begin{equation}
    {}_E\bra{0} e^{-\beta \H_0} = {}_E\bra{0}e^{-\beta E_0} e^{-\beta \H_S} = e^{-\beta \H_S}{}_E\bra{0} ~,
\end{equation}
where we assumed that $E_0 \coloneqq \vev{\H_E} =0$, by gauge freedom. For consistency with the contour representation, we define the thermal state $e^{-\beta \H_S}$ to live on $\tau = -i\beta$. Thus, we obtain
\begin{equation}
\label{sm-eq:evolution}
    \tilde \varrho_t =\vev{\tord \exp\biggl[-i\int_0^t \d\tau \,\V(\tau)\biggr]}  e^{-\beta \H_S}  \vev{\tord_{\!\downarrow} \exp\biggl[-i\int_0^{-i\beta} \d \tau \,\V(\tau)\biggr]} \vev{\drot \exp\biggl[+i\int_0^t \d\tau \,\V(\tau)\biggr]}~.
\end{equation}
Expanding the time-ordered exponentials acting on the left and on the right of the thermal state of the system, we have
\begin{align}
    \vev{\tord \exp\biggl[-i\int_0^t \d\tau \,\V(\tau)\biggr]} \op
        & = \sum_{n=0}^\infty \frac{(-i)^n}{n!} \sumint_{[0,t]} \d ^n \bm \tau \,\vev{\tord \bigl[B_1 \cdots B_n\bigr]}  \tord \bigl[A_1\cdots A_n \op\bigr]~,\\
    \op \vev{\tord_{\!\downarrow}  \exp\biggl[-i\int_0^{-i\beta} \d \tau \,\V(\tau)\biggr]}
        & = \sum_{n=0}^\infty \frac{(-i)^n}{n!} \sumint_{[0,-i\beta]} \d ^n \bm \tau  \,\vev{\tord_{\!\downarrow} \bigl[B_1 \cdots B_n\bigr]}  \tord_{\!\downarrow} \bigl[A_1\cdots A_n \op\bigr]~,\\
    \op \vev{\drot \exp\biggl[+i\int_0^t \d\tau \,\V(\tau)\biggr]}
        & = \sum_{n=0}^\infty \frac{(-i)^n}{n!} \sumint_{[t,0]}\d ^n \bm \tau \,\vev{\drot \bigl[B_1 \cdots B_n\bigr]}  \drot \bigl[A_1\cdots A_n \op\bigr]~,
\end{align}
where we adopted the shorthand notation $B_k = B_{\mu_k}(\tau_k)$, and summation over all $\mu_k$s is implied. Now, we define the Schwinger--Keldysh complex time contour as in Fig.~\ref{sm-fig:1}(a): this contour consists of three branches, namely $\cont_+(t)$, $\cont_M(\beta)$, and $\cont_-(t)$, defining the path $[t, 0] \cup [0, -i\beta]\cup [0, t]$ in the complex time plane. On the first branch lives the anti-time-ordered evolution operator, acting on the rightmost side of the system's thermal state in Eq.~\eqref{sm-eq:evolution}; then, again acting on the right of the initial state, on the Matsubara branch $\cont_{M}(\beta)$, the imaginary-time propagator restores the thermal state of the total Hamiltonian, effectively reestablishing the correlations of the system with the environment. Finally, the time-ordered propagator, living on the forward branch $\cont_-(t)$, acts on the left of the state, completing the evolution. The red wedges at the extremal points of each branch in Fig.~\ref{sm-fig:1}(a) represent projection operators $\ket{0}\bra{0}$ on the environment's ground state. Due to the presence of such projection operators, every branch of the contour is detached from the others, in the sense that there is no correlation between operators defined on different branches. We must take this property into account when calculating propagators, as the latter will be nonzero only when evaluated at time pairs defined on a single branch. First, we define the contour ordering $\tord_{\!\cont}$, which places on the right operators that live at ``earlier'' complex time in the sense of the contour in Fig.~\ref{sm-fig:1}(a).
Thus, we can finally write
\begin{equation}
    \tilde \varrho_t = \vev{\tord_{\!\cont} \biggl\{ \exp \biggl[-i \int_{\cont(t)}\d z\,\V(z)\biggr] e^{-\beta \H_S}\biggr\}}~,
\end{equation}
or equivalently
\begin{equation}
    \tilde \varrho_t = \sum_{n=0}^\infty \frac{(-i)^n}{n!} \sumint_{\cont(t)} \d ^n \bm z \,\vev{\tord_{\!\cont} \bigl[B_1 \cdots B_n\bigr]}  \tord_{\!\cont}\bigl[A_1\cdots A_n e^{-\beta \H_S}\bigr]~.
\end{equation}
We note that the choice of a continuous contour $\cont'(t) = [t, 0] \cup [0,-i\beta] \cup [-i\beta, t-i\beta]$ is possible, as depicted in Fig.~\ref{sm-fig:1}(b), but requires that the thermal state $e^{-\beta \H_S}$ be put at the very end of the contour, as we immediately see, from Eq.~\eqref{sm-eq:evolution}, that
\begin{equation}
    \begin{split}
    \vev{\tord \exp\biggl[-i\int_{\cont_-(t)} \d\tau \,\V(\tau)\biggr]}  e^{-\beta \H_S}
        & = e^{-\beta \H_S} \vev{\tord \exp\biggl[-i\int_{\cont_-'(t)} \d\tau \,\V(\tau)\biggr]}  e^{+\beta \H_S}  e^{-\beta \H_S} \\
        & =  e^{-\beta \H_S}\vev{\tord \exp\biggl[-i\int_{\cont_-'(t)} \d\tau \,\V(\tau)\biggr]}   ~,
    \end{split}
\end{equation}
where we passed from one contour to the other by exploiting the fact that
\begin{equation}
    \vev{\V(z_1-i\beta) \cdots \V(z_n-i\beta)} = \vev{ e^{\beta \H_0}\V(z_1) \cdots \V(z_n)e^{-\beta \H_0} } = e^{\beta \H_S} \vev{ \V(z_1) \cdots \V(z_n)} e^{-\beta \H_S}~.
\end{equation}

In the following, we keep employing the discontinuous contour $\cont(t)$, so that $\cont_+$ and $\cont_-$ lie on the real axis for every choice of the initial state. Now, we invoke Wick's theorem, which, together with the hypothesis of Gaussianity of the environment, allows us to rewrite any $n$-point correlator as a combination of products of two-point correlators:
\begin{align}
    \vev{\tord_{\!\cont} \bigl[B_1 \cdots B_{2m+1}\bigr]} & = 0~,\\
    \vev{\tord_{\!\cont} \bigl[B_1 \cdots B_{2m}\bigr]}  & = \frac{1}{m!\, 2^m} \sum_{\pi \in {\mathfrak S}_{2m}} \C_{\pi(1), \pi(2)} \cdots \C_{\pi(2m-1), \pi(2m)}~,
\end{align}
where we assumed that $\vev{B_k} \equiv 0$ $\forall k$, and we defined the contour-ordered two-point correlator
\begin{equation}
\label{sm-eq:detached-C}
    \C_{ij} \coloneqq
    \begin{cases}
    \C_{ij}^\drot = \vev{\drot\bigl[B_i B_j\bigr]} & {\rm if} \quad z_i, \,z_j \in \cont_+(t)~,\\
    \C_{ij}^M =\vev{\tord_{\!\downarrow}\bigl[B_i B_j\bigr]} & {\rm if} \quad z_i, \,z_j \in \cont_M(\beta)~,\\
    \C_{ij}^\tord =\vev{\tord\bigl[B_i B_j\bigr]} & {\rm if} \quad z_i, \,z_j \in \cont_-(t)~,\\
    0 & {\rm else}~.
    \end{cases}
\end{equation}
This definition of the two-point correlator takes into account the ``detaching'' property of the contour. For the interaction-picture operators, from Eq.~\eqref{sm-eq:Vtau}, we have
\begin{align}
    A_\mu(z) & = e^{i \H_S z} A_\mu e^{-i \H_S z}~,\\
    B_\mu(z) & = e^{i \H_E z} B_\mu e^{-i \H_E z}~.
\end{align}
From now on, we can follow the same steps as in the derivation of the GME~\cite{d2025exact}. By Wick's theorem, we have
\begin{align}
    \tilde \varrho_t & = \sum_{m=0}^{\infty} \frac{(-1)^m}{m!\, 2^m} \N_m(t)~,\\
    \N_m(t) & \coloneqq \sumint_{\cont(t)} \d^{2m} \bm z\,\C_{1,2} \cdots \C_{2m-1, 2m}\,\tord_{\!\cont}\bigl[A_1\cdots A_{2m} e^{-\beta \H_S}\bigr]~.
\end{align}
We are thus dealing with operator-valued functions defined on the Schwinger--Keldysh contour, i.e., $f(\bm z)$ with $\bm z \in [\cont(t)]^n$. The following result, proven in Ref.~\cite{d2025exact}, holds for such functions:
\begin{lemma}
\label{sm-lemma:ftc}
    Let $f(\bm z)$, with $\bm z = (z_1, \dots, z_n)^T$, be an operator-valued function $f :[\cont(t)]^n \to L[{\mathfrak H}_S]$, where $\cont(t)$ is the Schwinger--Keldysh contour and $L[{\mathfrak H}_S]$ is the space of linear operators on the Hilbert space of $S$. Given $\bm z$, define the notation $\bm z_{i}^{j} \coloneqq (z_i, \dots, z_j)^T$. Then,
    \begin{equation}
        \frac{\d}{\d t} \int_{\cont(t)} \d^n \bm z \,f(\bm z) = \sum_{k=1}^n \int_{\cont(t)} \d^{n-1} \bm w\,\bigl[ f(\bm w_{1}^{k-1}, t_-, \bm w_{k}^{n-1}) - f(\bm w_{1}^{k-1}, t_+, \bm w_{k}^{n-1})\bigr]~.
    \end{equation}
\end{lemma}
We also have the following
\begin{corollary}
    Let $f(\bm z)$ be as in Lemma~\ref{sm-lemma:ftc}. In case
    \begin{equation}
    \label{sm-eq:corollary-condition}
        \int_{\cont(t)} \d^{n-1}\bm w \,f(\bm w_{1}^{k-1}, t_{\pm}, \bm w_{k}^{n-1}) = \int_{\cont(t)} \d^{n-1} \bm w\, f(t_{\pm}, \bm w)
    \end{equation}
    holds for every $k \in \{1, \dots , n\}$, then
    \begin{equation}
    \label{sm-eq:corollary-consequence}
        \frac{\d}{\d t} \int_{\cont(t)}\d^n \bm z\,f(\bm z) = n\int_{\cont(t)} \d^{n-1} \bm w\,\bigl[f(t_-, \bm w) - f(t_+, \bm w)\bigr]~.
    \end{equation}
\end{corollary}
It is easy to verify that~\eqref{sm-eq:corollary-condition} holds for
\begin{equation}
    f(\bm z) = \sum_{\bm \mu} \C_{1,2} \cdots \C_{2m-1, 2m}\, \tord_{\!\cont} \bigl[A_1\cdots A_{2m} e^{-\beta \H_S}\bigr]~.
\end{equation}
Therefore, we can use Eq.~\eqref{sm-eq:corollary-consequence} to evaluate the time derivative of $\N_m(t)$. Using the notation $A_{\underline i}^{\pm} \coloneqq A_{\mu_i}(t_{\pm})$, we have
\begin{align}
    f(t_-, \bm w)
        & = \sum_{\bm \mu} \C_{\underline 1,2}^- \cdots \C_{2m-1, 2m}\, \tord_{\!\cont} \bigl[A_{\underline 1}^-A_2\cdots A_{2m} e^{-\beta \H_S}\bigr]
        = \sum_{\bm \mu} \C_{\underline 1,2}^- \cdots \C_{2m-1, 2m} \,A_{\underline 1}\tord_{\!\cont} \bigl[A_2\cdots A_{2m} e^{-\beta \H_S}\bigr]~,\\
    f(t_+, \bm w)
        & = \sum_{\bm \mu} \C_{\underline 1,2}^+ \cdots \C_{2m-1, 2m}\, \tord_{\!\cont} \bigl[A_{\underline 1}^+A_2\cdots A_{2m} e^{-\beta \H_S}\bigr]
        = \sum_{\bm \mu} \C_{\underline 1,2}^+ \cdots \C_{2m-1, 2m} \,\tord_{\!\cont} \bigl[A_2\cdots A_{2m} e^{-\beta \H_S}\bigr]A_{\underline 1}~.
\end{align}
Thus,
\begin{equation}
    \frac{\d \N_m(t)}{\d t} = 2m \int_{\cont(t)} \d^{2m-1} \bm w\,\Bigl(\C_{\underline 1,2}^-A_{\underline 1}\,\tord_{\!\cont} \bigl[A_2\cdots A_{2m} e^{-\beta \H_S}\bigr] - \C_{\underline 1,2}^+\,\tord_{\!\cont} \bigl[A_2\cdots A_{2m} e^{-\beta \H_S}\bigr] A_{\underline 1}\Bigr) \C_{3,4}\cdots \C_{2m-1, 2m}~.
\end{equation}
The next step involves the following lemma (equivalent to Lemma~D.2 in Ref.~\cite{d2025exact}):
\begin{equation}
    \tord_{\!\cont} \bigl[A_0 A_1 \cdots A_{2m} R_0\bigr] = \overline{A_0\, \tord_{\!\cont} \bigl[A_1 \cdots A_{2m} R_0\bigr]} - \sum_{j=1}^{2m} \Sigma_{0,j}\, \tord_{\!\cont} \bigl[A_1 \cdots A_{j-1} A_{j+1} \cdots A_{2m} R_0\bigr]~,
\end{equation}
where
\begin{equation}
\label{sm-eq:self-energy}
    \overline{A_0 \op} \coloneqq
    \begin{cases}
        A_0 \op & {\rm if} \quad  z_0 \in \cont_-(t)~,\\
        \op A_0 & {\rm if} \quad z_0 \in \cont_+(t)~,
    \end{cases}
    \qquad
    \Sigma_{ij} \coloneqq
    \begin{cases}
        + \theta_{z_i \prec z_j} \bigl[A_i, A_j\bigr]& {\rm if} \quad z_i \in \cont_-(t)~,\\
        - \theta_{z_i \succ z_j} \bigl[A_i, A_j\bigr]& {\rm if} \quad z_i \in \cont_+(t)~.
    \end{cases}
\end{equation}
Applying this iteratively allows us to close the master equation, obtaining
\begin{equation}
    \frac{\d \N_m(t)}{\d t} = \sum_{k=1}^m \frac{(-1)^{k+1}(2m)!!}{(2m-2k)!!}\, \hat{\cal S}_k(t) \N_{m-k}(t)~,
\end{equation}
with
\begin{equation}
    \hat{\cal S}_k(t) \op \coloneqq \sumint_{\cont(t)} \d^{2k-1} \bm z\,\Bigl(\C_{\underline 1,2}^-A_{\underline 1}\overline{A_{2k}\op}- \C_{\underline 1,2}^+\overline{ A_{2k} \op } A_{\underline 1}\Bigr) \Sigma_{2,3}\C_{3,4}\Sigma_{4,5}\cdots \Sigma_{2k-2, 2k-1}\C_{2k-1, 2k}~.
\end{equation}
The sum on $m$ can be performed, yielding
\begin{equation}
    \frac{\d \tilde \varrho_t}{\d t} = -\sum_{k=1}^\infty \hat{\cal S}_k(t) \tilde \varrho_t~.
\end{equation}
An exact summation over $k$ yields, given the definition of the dressed propagator
\begin{equation}
\label{sm-eq:dyson-compact}
    \G_{\mu\nu}(z, w)  = \C_{\mu\nu}(z,w) + \sumint_{\cont(t)} \d^2\bm u \,\G_{\mu,1}(z, u_1)\, \Sigma_{1,2}(u_1,u_2)\, \C_{2,\nu}(u_2, w)~,
\end{equation}
the final form of the non-Hermitian master equation:
\begin{equation}
    \frac{\d \tilde \varrho_t}{\d t} = \sum_{\mu,\nu}\int_{\cont(t)}\d z \,\bigl[\G_{\mu\nu}(t_+, z)\, \overline{A_\nu(z) \tilde \varrho_t}\, A_\mu(t) -\G_{\mu\nu}(t_-, z)\, A_\mu(t)\,\overline{A_\nu(z) \tilde \varrho_t}  \bigr]~.
\end{equation}

Moreover, since the branches of the contour are ``detached'' due to the environment projection operators, $\G(z, w)$, in an analogous fashion to $\C(z, w)$, is nonzero only if both $z$ and $w$ lie on the same branch. Therefore, by Eq.~\eqref{sm-eq:self-energy}, we have
\begin{align}
    \G_{\mu\nu}(t_+, z)\, \overline{A_\nu(z) \tilde \varrho_t}\, A_\mu(t) & = \G_{\mu\nu}(t_+, z)\,\tilde \varrho_t A_\nu(z)  A_\mu(t) ~,\\
    \G_{\mu\nu}(t_-, z)\, A_\mu(t)\,\overline{A_\nu(z) \tilde \varrho_t} & =  \G_{\mu\nu}(t_-, z)\, A_\mu(t) A_\nu(z) \tilde \varrho_t~,
\end{align}
and the Matsubara branch $\cont_M(\beta)$ does not contribute. Thus,
\begin{equation}
    \begin{split}
    \frac{\d \tilde \varrho_t}{\d t}
        & = \sum_{\mu,\nu}\int_{\cont(t)}\d z \,\bigl[\G_{\mu\nu}(t_+, z)\,\tilde \varrho_t A_\nu(z)  A_\mu(t)  -\G_{\mu\nu}(t_-, z)\, A_\mu(t) A_\nu(z) \tilde \varrho_t \bigr]\\
        & = \sum_{\mu,\nu}\left[\int_{\cont_+(t)}\d z \,\G^\drot_{\mu\nu}(t, z)\,\tilde \varrho_t A_\nu(z)  A_\mu(t)  -\int_{\cont_-(t)}\d z \,\G^\tord_{\mu\nu}(t, z)\, A_\mu(t) A_\nu(z) \tilde \varrho_t \right]\\
        & = -\sum_{\mu,\nu}\int_{0}^t\d \tau \,\bigl[\G^\drot_{\mu\nu}(t, \tau)\,\tilde \varrho_t A_\nu(\tau)  A_\mu(t)  +\G^\tord_{\mu\nu}(t, \tau)\, A_\mu(t) A_\nu(\tau) \tilde \varrho_t \bigr]~.
    \end{split}
\end{equation}
Now that we have derived a general, real-time master equation, we must complete the initial-value problem by handling the initial conditions. We recall that we have
\begin{equation}
    \tilde \varrho_0 =  e^{-\beta \H_S} \vev{W(\beta)} = e^{-\beta \H_S} \vev{\tord_{\!\downarrow}  \exp\biggl[-i\int_0^{-i\beta} \d \tau \,\V(\tau)\biggr]}~.
\end{equation}
The procedure is identical to the one above, but the fundamental theorem of calculus on this branch is
\begin{equation}
    \frac{\d}{\d \beta} \int_{\cont_M(\beta)} \d^n \bm z\,f(\bm z) = -in  \int_{\cont_M(\beta)} \d^{n-1} \bm w\,f(-i\beta, \bm w)~.
\end{equation}
This yields
\begin{equation}
    \begin{split}
        \frac{\d \vev{W(\beta)}}{\d \beta}
            & = i \sum_{\mu,\nu}\int_{\cont_M(\beta)}\d z\,\G_{\mu\nu}(-i\beta, z)\, A_\mu(-i\beta) A_\nu(z) \vev{W(\beta)} \\
            & = i \sum_{\mu,\nu}\int_{0}^{-i\beta}\d z\,\G^M_{\mu\nu}(-i\beta, z)\, A_\mu(-i\beta) A_\nu(z) \vev{W(\beta)}~,
    \end{split}
\end{equation}
where $\G^M_{\mu\nu}(z, w) = \G_{\mu\nu}(z \in \cont_M, w\in \cont_M)$ solves the independent Dyson equation
\begin{equation}
    \G^M_{\mu\nu}(z, w) = \C^M_{\mu\nu}(z, w) + \sumint_{\cont_M(\beta)} \d^2\bm u \,\G^M_{\mu,1}(z, u_1)\, \Sigma^M_{1,2}(u_1,u_2)\, \C^M_{2,\nu}(u_2, w)~,
\end{equation}
and $\C^M_{\mu\nu}(z, w) = \vev{\tord_{\!\downarrow}\bigl[B_\mu(z) B_\nu(w)\bigr]}$. From this, we can derive an equation for the initial state. We have
\begin{equation}
\label{sm-eq:drho-dbeta}
    \begin{split}
        \frac{\d \tilde \varrho_0}{\d \beta}
            & = -\H_S \tilde \varrho_0 + e^{-\beta \H_S}\frac{\d \vev{W(\beta)}}{\d \beta} \\
            & = -\H_S \tilde \varrho_0 + i \sum_{\mu,\nu}\int_{0}^{-i\beta}\d z\,\G^M_{\mu\nu}(-i\beta, z)\, e^{-\beta \H_S}A_\mu(-i\beta) A_\nu(z)\, e^{+\beta \H_S}\tilde \varrho_0\\
            & = -\H_S \tilde \varrho_0 + i \sum_{\mu,\nu}\int_{0}^{-i\beta}\d z\,\G^M_{\mu\nu}(-i\beta, z)\, e^{-\beta \H_S}e^{\beta \H_S}A_\mu(0)e^{-\beta \H_S} A_\nu(z)\, e^{\beta \H_S}\tilde \varrho_0\\
            & = -\H_S \tilde \varrho_0 + i \sum_{\mu,\nu}\int_{0}^{-i\beta}\d z\,\G^M_{\mu\nu}(-i\beta, z)\, A_\mu(0) A_\nu(z+i\beta)\,\tilde \varrho_0~.
    \end{split}
\end{equation}
We close our derivation by turning back to the Schr\"odinger picture, with $\tilde \rho_t = e^{-i\H_St} \tilde \varrho_t e^{i\H_St} $. We have
\begin{equation}
    \begin{split}
        \frac{\d \tilde \rho_t}{\d t} +i \bigl[\H_S, \tilde \rho_t\bigr]
            & =  e^{-i\H_St} \frac{\d \tilde \varrho_t}{\d t} e^{i\H_St} \\
            & = -\sum_{\mu,\nu}\int_{0}^t\d \tau \,\bigl[\G^\drot_{\mu\nu}(t, \tau)\, e^{-i\H_St} \tilde\varrho_t A_\nu(\tau)  A_\mu(t)e^{i\H_St}
              +\G^\tord_{\mu\nu}(t, \tau)\, e^{-i\H_St}A_\mu(t) A_\nu(\tau) \tilde \varrho_t e^{i\H_St}  \bigr] \\
            & = -\sum_{\mu,\nu}\int_{0}^t\d \tau \,\bigl[\G^\drot_{\mu\nu}(t, \tau)\, e^{-i\H_St} e^{i\H_St} \tilde \rho_t e^{-i\H_St}  A_\nu(\tau)  e^{i\H_St}A_\mu(0)e^{-i\H_St}e^{i\H_St} \\
            & \phantom{= -\sum_{\mu,\nu}\int_{0}^t\d \tau \,\bigl[}+\G^\tord_{\mu\nu}(t, \tau)\, e^{-i\H_St}e^{i\H_St}A_\mu(0)e^{-i\H_St} A_\nu(\tau) e^{i\H_St} \tilde \varrho_t e^{-i\H_St} e^{i\H_St}  \bigr]\\
            & = -\sum_{\mu,\nu}\int_{0}^t\d \tau \,\bigl[\G^\drot_{\mu\nu}(t, \tau)\, \tilde\rho_t A_\nu(\tau-t)  A_\mu(0)   +\G^\tord_{\mu\nu}(t, \tau)\, A_\mu(0) A_\nu(\tau- t) \tilde \rho_t \bigr]~.
    \end{split}
\end{equation}
Equation~\eqref{sm-eq:drho-dbeta} is unaffected in form by the picture change, since $\tilde\rho_0 = \tilde\varrho_0$. Thus, the full problem of non-Hermitian dynamics with initial correlations is identified by
\begin{align}
\label{sm-eq:me-t-long}
    \frac{\d \tilde \rho_t}{\d t}  & = -i \bigl[\H_S, \tilde \rho_t\bigr]-\sum_{\mu,\nu}\int_{0}^t\d \tau \,\Bigl(\G^\tord_{\mu\nu}(t, \tau)\, A_\mu(0) A_\nu(\tau- t) \tilde \rho_t +\G^\drot_{\mu\nu}(t, \tau)\, \tilde\rho_t A_\nu(\tau-t)  A_\mu(0) \Bigr)~,\\
\label{sm-eq:me-beta}
    \frac{\d \tilde \rho_0}{\d \beta} & =-\H_S \tilde \rho_0  + \sum_{\mu,\nu}\int_{0}^{\beta}\d \beta'\,\G^M_{\mu\nu}(-i\beta, -i\beta')\, A_\mu(0) A_\nu(i\beta-i\beta')\,\tilde \rho_0~.
\end{align}
An even simpler form can be found, just by proving that one of the terms in the dissipator on the right-hand side of Eq.~\eqref{sm-eq:me-t-long} is the Hermitian conjugate of the other. Since $\G^\drot_{\mu\nu}(t, \tau) = \bigl[\G^\tord_{\bar \mu \bar \nu}(t, \tau)\bigr]^*$, where $A_{\bar\mu}\coloneqq A_\mu^\dagger$ [see Ref.~\cite{d2025exact}], we have
\begin{equation}
    \begin{split}
        \frac{\d \tilde \rho_t}{\d t}  +i \bigl[\H_S, \tilde \rho_t\bigr]
            & = -\sum_{\mu,\nu}\int_{0}^t\d \tau \,\Bigl(\G^\tord_{\mu\nu}(t, \tau)\, A_\mu(0) A_\nu(\tau- t) \tilde \rho_t +\G^\drot_{\mu\nu}(t, \tau)\, \tilde\rho_t A_\nu(\tau-t)  A_\mu(0) \Bigr)\\
            & = -\sum_{\mu,\nu}\int_{0}^t\d \tau \,\Bigl(\G^\tord_{\mu\nu}(t, \tau)\, A_\mu(0) A_\nu(\tau- t) \tilde \rho_t +\bigl[\G^\tord_{\bar \mu\bar \nu}(t, \tau)\bigr]^*\, \tilde\rho_t A_{\bar \nu}^\dagger(\tau-t)  A_{\bar \mu}^\dagger(0)  \Bigr)\\
            & = -\sum_{\mu,\nu}\int_{0}^t\d \tau \,\Bigl(\G^\tord_{\mu\nu}(t, \tau)\, A_\mu(0) A_\nu(\tau- t) \tilde \rho_t +\bigl[\G^\tord_{\mu\nu}(t, \tau)\bigr]^*\, \tilde\rho_t A_{\nu}^\dagger(\tau-t)  A_{\mu}^\dagger(0)  \Bigr)\\
            & = -\sum_{\mu,\nu}\int_{0}^t\d \tau \,\Bigl(\G^\tord_{\mu\nu}(t, \tau)\, A_\mu(0) A_\nu(\tau- t) \tilde \rho_t +\hc \Bigr)~.
    \end{split}
\end{equation}
Thus, the complete problem is identified by (defining $\zeta \coloneqq -i\beta$)
\begin{align}
\label{sm-eq:me-t}
    \frac{\d \tilde \rho_t}{\d t}  & = -i \bigl[\H_S, \tilde \rho_t\bigr]-\sum_{\mu,\nu}\int_{0}^t\d \tau \,\Bigl(\G^\tord_{\mu\nu}(t, \tau)\, A_\mu(0) A_\nu(\tau- t) \tilde \rho_t +\hc \Bigr)~,\\
\label{sm-eq:imaginary-time}
    \frac{\d \tilde \rho_0(\zeta)}{\d \zeta} & =-i\H_S \tilde \rho_0(\zeta)  - \sum_{\mu,\nu}\int_{0}^\zeta\d \zeta'\,\G^M_{\mu\nu}(\zeta, \zeta')\, A_\mu(0) A_\nu(\zeta'-\zeta)\,\tilde \rho_0(\zeta)~,
\end{align}
together with $\tilde \rho_0(\zeta=0) = \1$, where the integral on $[0,\zeta]$, with slight abuse of notation, is intended to be calculated along the $\cont_M(\beta)$ branch of the Schwinger--Keldysh contour. We can also define the contour-valued non-Hermitian Hamiltonian
\begin{equation}
    \tilde \H(z) \coloneqq \H_S -i  \sum_{\mu,\nu}\int_{0}^z\d w \,\G_{\mu\nu}(z, w)\, A_\mu(0) A_\nu(w- z)~,
\end{equation}
with $z, w \in \cont(t)$, such that, writing $\tilde\H_t \coloneqq \tilde\H(z = t\in\cont_-)$ and $\tilde\H_\zeta \coloneqq \tilde\H(z = \zeta\in\cont_M)$,
\begin{align}
        \frac{\d \tilde \rho_t}{\d t}  & = -i \tilde \H_t \tilde \rho_t + i \tilde \rho_t\tilde \H_t ^\dagger ~,\\
        \frac{\d \tilde \rho_0(\zeta)}{\d \zeta} & = -i \tilde\H_\zeta \tilde \rho_0(\zeta)~.
\end{align}
%

\subsubsection{Physical-time Dyson equation}
%
Only $\G^\tord(t,\tau)$ with $\tau\leq t$ enters the NH-GME. In terms of the bath correlation function $\chi_{\mu\nu}(s)\coloneqq\vev{B_\mu(s)B_\nu(0)}$, the bare, time-ordered GF is $\C^\tord(s) = \theta(s)\chi(s)+\theta(-s)\chi^T(-s)$. Writing $\Sigma^\tord(u,v) = \theta(v-u)\,\varsigma(u-v)$, with $\varsigma_{\mu\nu}(s)\coloneqq[A_\mu(s),A_\nu(0)]$, Eq.~\eqref{eq:dyson} becomes
\begin{equation}
    \G^\tord(t,\tau) = \chi(t-\tau) + \int_\tau^t\d v\int_0^v\d u\,\G^\tord(t,u)\,\varsigma(u-v)\,\chi(v-\tau) + \int_0^\tau\d v\int_0^v\d u\,\G^\tord(t,u)\,\varsigma(u-v)\,\chi^T(\tau-v)~,
\end{equation}
i.e., $\G^\tord = \chi + (\I_1+\I_2)\G^\tord$, with $\I_{1,2}$ the two linear functionals on the right-hand side. We solve it as the fixed point of $\G^\tord_n = \chi + (\I_1+\I_2)\G^\tord_{n-1}$, with $\G^\tord_0 = \chi$. The maps are applied iteratively $N$ times until we achieve convergence in Frobenius norm $\|\bullet\|_2$ within a certain relative tolerance $\epsilon$, i.e.,
\begin{equation}
    \Bigl\|\G^{\tord}_{N}- \G^{\tord}_{N-1}\Bigr\|_2^2 \coloneqq\sum_{i,j} \int_{0}^t \d u \int_{0}^{u} \d v\, \Bigl|\bigl[\G^{\tord}_{N}(u, v)\bigr]_{ij}- \bigl[\G^{\tord}_{N-1}(u, v)\bigr]_{ij}\Bigr|^2 < \epsilon^2 \bigl\|\G^{\tord}_{N}\bigr\|_2^2~.
\end{equation}
In this work, we have fixed $\epsilon = 10^{-7}$.

\section{Quadratic bosonic systems}
\label{sm:quadratic}
%
\subsection{Non-Hermitian Hamiltonian and loss operator}
With $A_\mu(s) = \sum_j\AA_{\mu j}(s)r_j$, the memory term in Eq.~\eqref{eq:NH-hamiltonian} is a quadratic form in the quadratures, defined by the memory integral $\M_t$ in Eq.~\eqref{eq:M-matrix}:
\begin{equation}
    \tilde\H_t = \H_S - i\,\bm{r}^T\M_t\,\bm{r}~.
\end{equation}
Since $r_ir_j = \frac{1}{2}\{r_i,r_j\} + \frac{i}{2}\Omega_{ij}$, only the symmetric part of $\M_t$ contributes to the operator part, while the antisymmetric part gives a $c$-number, $\bm{r}^T\M_t\bm{r} = \frac{1}{2}\bm{r}^T(\M_t+\M_t^T)\bm{r} - \frac{i}{2}\tr[\Omega\M_t]$. Separating real and imaginary parts, we obtain
\begin{equation}
    \tilde\H_t = \frac{1}{2}\bm{r}^T\bigl(h+\lambda_t-i\gamma_t\bigr)\bm{r} - \frac{i}{2}\gamma_t^{(0)} + c_t~,
\end{equation}
with $\lambda_t$, $\gamma_t$ and $\gamma^{(0)}_t = \tr[\Omega\Im\M_t]$ as in the main text, and $c_t\coloneqq-\frac{1}{2}\tr[\Omega\Re\M_t]\in\mathbb R$. The Hermitian part and the loss operator thus read
\begin{equation}
    \H_t = \frac{1}{2}\bm{r}^T(h+\lambda_t)\,\bm{r} + c_t~,\qquad \Gamma_t = \bm{r}^T\gamma_t\,\bm{r} + \gamma^{(0)}_t~.
\end{equation}
The constant $c_t$ only contributes a global phase to $M_t$, which cancels in $\tilde\rho_t$, and we drop it henceforth. Since $\tilde\H_t$ is quadratic, its spectrum follows from the normal modes: the eigenvalues of $i\Omega(h+\lambda_t-i\gamma_t)$ come in pairs $\pm\omega_k(t)$, where we choose the branch $\omega_k(t)$ connected to the free frequencies at $t=0$, and $E_{\bm{n}}(t) = \sum_kn_k\omega_k(t) + \varepsilon_0(t)$, with $\varepsilon_0 = \sum_k\omega_k/2 - \frac{i}{2}\gamma^{(0)}_t$.

\subsection{Moment equations}
\label{sm:moments}
Expectation values of the unnormalized state evolve as $\frac{\d}{\d t}\tr[\tilde\rho_tO] = \tr[\tilde\rho_t\,\L_t^\dagger O]$, with adjoint generator $\L_t^\dagger O = i[\H_t,O] - \frac{1}{2}\{\Gamma_t,O\}$. For the normalized expectation values $\ev{O} = \tr[\tilde\rho_tO]/p_t$, since $\L_t^\dagger\1 = -\Gamma_t$, we have
\begin{equation}
\label{sm-eq:expval}
    \frac{\d\ev{O}}{\d t} = \ev{\L_t^\dagger O} + \ev{\Gamma_t}\ev{O}~,
    \qquad
    \frac{\d \ln p_t}{\d t} = -\ev{\Gamma_t}~.
\end{equation}
We work with the second moments $K_{ij}\coloneqq\ev{r_ir_j}$, related to the covariance matrix by
\begin{equation}
    K = \frac{1}{2}\bigl(\sigma + i\Omega\bigr) + \bar{\bm r}\bar{\bm r}^T~,
\end{equation}
so that $\ev{\Gamma_t} = \frac{1}{2}\tr[\gamma_t\sigma] + \bar{\bm{r}}^T\gamma_t\bar{\bm{r}} + \gamma^{(0)}_t$, which gives Eq.~\eqref{eq:probability}. For a Gaussian state, Wick's theorem applied to the fluctuations $\delta_i = r_i - \bar r_i$ expresses higher moments through $K$ and $\bar{\bm r}$:
\begin{align}
    \ev{r_ir_jr_k} &= K_{ij}\bar r_k + K_{ik}\bar r_j + K_{jk}\bar r_i - 2\bar r_i\bar r_j\bar r_k~,\\
    \ev{r_ir_jr_kr_q} &= K_{ij}K_{kq} + K_{ik}K_{jq} + K_{iq}K_{jk} - 2\bar r_i\bar r_j\bar r_k\bar r_q~.
\end{align}
Inserting $O = r_k$ and $O = r_kr_q$ in Eq.~\eqref{sm-eq:expval}, using $[r_ir_j,r_k] = -i(\Omega_{ki}r_j + \Omega_{kj}r_i)$ for the unitary part and the above correlators for the dissipative part, the terms proportional to $\gamma_t^{(0)}$ cancel, and we obtain the closed system
\begin{align}
    \frac{\d\bar{\bm r}}{\d t} &= \Bigl[\J_t - \bigl(2K - i\Omega\bigr)\gamma_t + 2\bigl(\bar{\bm r}^T\gamma_t\bar{\bm r}\bigr)\1\Bigr]\bar{\bm r}~,\\
    \frac{\d K}{\d t} &= \Omega(h+\lambda_t+i\gamma_t)K + K\bigl[\Omega(h+\lambda_t+i\gamma_t)\bigr]^\dagger - 2K\gamma_tK + 2\bigl(\bar{\bm r}^T\gamma_t\bar{\bm r}\bigr)\bar{\bm r}\bar{\bm r}^T~.
\end{align}
Since $2K - i\Omega = \sigma + 2\bar{\bm r}\bar{\bm r}^T$, the cubic terms in $\bar{\bm r}$ cancel in the first equation, which reduces to Eq.~\eqref{eq:drift}. Using $\dot\sigma = 2\dot K - 2(\bar{\bm r}\dot{\bar{\bm r}}^T + \dot{\bar{\bm r}}\bar{\bm r}^T)$, all terms depending on $\bar{\bm r}$ cancel as well, which yields the Riccati equation~\eqref{eq:riccati}.

As a check, for Markovian loss, $\tilde\H = (\omega_0 - \frac{i}{2}\kappa)\ad{}\a{}$, we have $\gamma = \frac{\kappa}{2}\1$, $\lambda = 0$ and $\gamma^{(0)} = -\frac{\kappa}{2}$: the vacuum ($\sigma = \1$, $\bar{\bm{r}} = 0$) is a dark state, coherent amplitudes decay at rate $\kappa/2$, and Eq.~\eqref{eq:gaussian-criterion} is saturated.

For initially correlated states, Eq.~\eqref{sm-eq:imaginary-time} gives $\d\tilde\rho_0/\d\beta = -\tilde\H_\zeta\tilde\rho_0$, with $\tilde\H_\zeta = \frac{1}{2}\bm r^T\tilde h_\zeta\bm r$ up to a $c$-number and $\tilde h_\zeta$ complex symmetric. Since only left multiplication is involved, the same steps give
\begin{align}
    \frac{\d\bar{\bm r}}{\d\beta} &= -\frac{1}{2}\bigl(\sigma + i\Omega\bigr)\tilde h_\zeta\,\bar{\bm r}~,\\
    \frac{\d\sigma}{\d\beta} &= -\frac{i}{2}\Omega\tilde h_\zeta\sigma - \frac{i}{2}\sigma\bigl(\Omega\tilde h_\zeta\bigr)^T - \frac{1}{2}\sigma\tilde h_\zeta\sigma - \frac{1}{2}\Omega\tilde h_\zeta\Omega~,
\end{align}
which determine the moments of the initial state $\tilde\rho_0$.

\subsection{Gaussian criterion for CP--TNI-divisibility}
\label{sm:criterion}
For any state with displacement $\bar{\bm{r}}$ and covariance matrix $\sigma$, $\ev{\Gamma_t} = \frac{1}{2}\tr[\gamma_t\sigma] + \bar{\bm{r}}^T\gamma_t\bar{\bm{r}} + \gamma_t^{(0)}$. If $\gamma_t\ngeq 0$, a displacement along an eigenvector of $\gamma_t$ with negative eigenvalue makes $\ev{\Gamma_t}$ arbitrarily negative. If $\gamma_t\geq 0$, possibly singular, the Robertson--Schr\"odinger uncertainty relation $\sigma + i\Omega\geq 0$, together with its complex conjugate $\sigma - i\Omega\geq 0$, implies $\gamma_t^{1/2}\sigma\gamma_t^{1/2}\geq\pm i\gamma_t^{1/2}\Omega\gamma_t^{1/2}$. Projecting onto the positive and negative spectral subspaces of the Hermitian matrix $i\gamma_t^{1/2}\Omega\gamma_t^{1/2}$ gives $\tr[\gamma_t\sigma]\geq\|i\gamma_t^{1/2}\Omega\gamma_t^{1/2}\|_1 = 2\sum_k\nu_k$, where $\nu_k$ are the moduli of the eigenvalues of $i\Omega\gamma_t$, which coincide with those of $i\gamma_t^{1/2}\Omega\gamma_t^{1/2}$. Hence $\frac{1}{2}\tr[\gamma_t\sigma]\geq\sum_k\nu_k$, and the bound is attained, or approached when $\gamma_t$ is singular, by the undisplaced Gaussian state diagonalizing $\gamma_t$ in the sense of Williamson's theorem~\cite{williamson1936algebraic, serafini2017quantum}. Therefore $\inf_\rho\ev{\Gamma_t} = \gamma_t^{(0)}+\sum_k\nu_k$, which, by Theorem~\ref{thm:tni}, proves Eq.~\eqref{eq:gaussian-criterion}.

\section{Details on the models}
\label{sm:toys}
%
In this appendix, we provide the details of the two models discussed in the main text. In both cases, every bath is initially in its vacuum and is characterized by a Lorentzian spectral density with an exponential cutoff:
\begin{equation}
    J(\omega) = \frac{\eta\,\Gamma_L/\pi}{(\omega-\omega_L)^2+\Gamma_L^2}\,e^{-|\omega-\omega_L|/\omega_c}~,
\end{equation}
from which the bath correlation function follows as $\chi(s) = \int_0^\infty\d\omega\,J(\omega)e^{-i\omega s}$. The parameters employed in the simulations are listed in Tab.~\ref{smtab:params}.

\begin{table}[h]
    \centering
    \begin{tabular}{lccccc}
        \toprule
        Model & $\eta$ & $\omega_L$ & $\Gamma_L$ & $\omega_c$ & $\omega_0T$  \\
        \midrule
        Caldeira--Leggett & $0.04$ & $0.5$ & $0.1$ & $10$ & $30$  \\
        Dimer, bath 1 & $0.04$ & $1.012$ & $0.2$ & $10$ & $10$  \\
        Dimer, bath 2 & $0.0021$ & $1$ & $0.2$ & $10$ & $10$ \\
        \bottomrule
    \end{tabular}
    \caption{Parameters of the spectral densities, in units of the free frequency $\omega_0 = 1$; $T$ is the final time of the simulations. For the dimer, the beam-splitter coupling is $g = 0.045$.}
    \label{smtab:params}
\end{table}

\emph{Caldeira--Leggett model.} The system Hamiltonian is $\H_S = \frac{1}{2}(p^2+x^2)$, and the system--environment coupling is $\V = x\otimes X$, so that $\varsigma(s) = -i\sin s$ and $\AA(s) = (\cos s,\ \sin s)$. Since only $x$ couples to the environment, the memory integral $\M_t$ has a single nonzero row, and it is immediate to see that
\begin{equation}
    \gamma_t + i\lambda_t = \int_0^t\d\tau\,\G^\tord(t,\tau)
    \begin{pmatrix}
        2\cos(t-\tau) & -\sin(t-\tau)\\
        -\sin(t-\tau) & 0
    \end{pmatrix}~,
\end{equation}
whence $\gamma_{pp}\equiv0$. As a consequence, we have
\begin{equation}
    \det\gamma_t = -\gamma_{xp}^2 = - \left[\Re\int_0^t\d\tau\,\G^\tord(t,\tau)\sin(t-\tau)\right]^2\leq 0 ~,
\end{equation}
which yields the eternal CP--TNI-indivisibility discussed in the main text. The initial state employed in Fig.~\ref{fig:2}(b) is a squeezed coherent state.

\emph{Dissipative dimer.} Each mode couples to its own bath through the number-conserving potential $\V = \sum_{n} \bigl(k_{1,n} \ad{} c_{1, n} + k_{2,n} \bd{} c_{2, n} \bigr) + \hc$ The free single-particle propagator of the dimer reads
\begin{equation}
    e^{-ihs} =  e^{-i\omega_0s}\begin{pmatrix}\cos gs & -i\sin gs\\ -i\sin gs & \cos gs\end{pmatrix}~,
\end{equation}
while, at zero temperature, $\chi$ is diagonal in the bath index. The NH Hamiltonian is thus number conserving, i.e., $\tilde\H_t = \bm\alpha^\dagger\tilde h_t\bm\alpha$, with $\tilde h_t = h - i\M_{ab}(t)$, where $\M_{ab}(t)$ is the block of $\M_t$ acting on $(a,b)$. In the Markovian limit, the eigenvalues of $\tilde h$ read
\begin{equation}
    \varepsilon_\pm = \omega_0 - \frac{i}{4}(\gamma_a+\gamma_b)\pm\sqrt{g^2-\frac{(\gamma_a-\gamma_b)^2}{16}}~,
\end{equation}
and coalesce at the EP $|\gamma_a-\gamma_b| = 4g$. In the exact dynamics, instead, the EP is crossed in time; it is possible to achieve the time-local crossing of the EP by tuning the bath parameters as in Tab.~\ref{smtab:params}.

\end{document}

%% file: figs/fig1.pdf_tex
\begingroup%
  \makeatletter%
  \providecommand\color[2][]{%
    \errmessage{(Inkscape) Color is used for the text in Inkscape, but the package 'color.sty' is not loaded}%
    \renewcommand\color[2][]{}%
  }%
  \providecommand\transparent[1]{%
    \errmessage{(Inkscape) Transparency is used (non-zero) for the text in Inkscape, but the package 'transparent.sty' is not loaded}%
    \renewcommand\transparent[1]{}%
  }%
  \providecommand\rotatebox[2]{#2}%
  \newcommand*\fsize{\dimexpr\f@size pt\relax}%
  \newcommand*\lineheight[1]{\fontsize{\fsize}{#1\fsize}\selectfont}%
  \ifx\svgwidth\undefined%
    \setlength{\unitlength}{98.26128622bp}%
    \ifx\svgscale\undefined%
      \relax%
    \else%
      \setlength{\unitlength}{\unitlength * \real{\svgscale}}%
    \fi%
  \else%
    \setlength{\unitlength}{\svgwidth}%
  \fi%
  \global\let\svgwidth\undefined%
  \global\let\svgscale\undefined%
  \makeatother%
  \begin{picture}(1,0.91102445)%
    \lineheight{1}%
    \setlength\tabcolsep{0pt}%
    \put(0,0){\includegraphics[width=\unitlength,page=1]{fig1.pdf}}%
  \end{picture}%
\endgroup%

%% file: figs/contour1.pdf_tex
\begingroup%
  \makeatletter%
  \providecommand\color[2][]{%
    \errmessage{(Inkscape) Color is used for the text in Inkscape, but the package 'color.sty' is not loaded}%
    \renewcommand\color[2][]{}%
  }%
  \providecommand\transparent[1]{%
    \errmessage{(Inkscape) Transparency is used (non-zero) for the text in Inkscape, but the package 'transparent.sty' is not loaded}%
    \renewcommand\transparent[1]{}%
  }%
  \providecommand\rotatebox[2]{#2}%
  \newcommand*\fsize{\dimexpr\f@size pt\relax}%
  \newcommand*\lineheight[1]{\fontsize{\fsize}{#1\fsize}\selectfont}%
  \ifx\svgwidth\undefined%
    \setlength{\unitlength}{152.55836907bp}%
    \ifx\svgscale\undefined%
      \relax%
    \else%
      \setlength{\unitlength}{\unitlength * \real{\svgscale}}%
    \fi%
  \else%
    \setlength{\unitlength}{\svgwidth}%
  \fi%
  \global\let\svgwidth\undefined%
  \global\let\svgscale\undefined%
  \makeatother%
  \begin{picture}(1,0.37621581)%
    \lineheight{1}%
    \setlength\tabcolsep{0pt}%
    \put(0,0){\includegraphics[width=\unitlength,page=1]{contour1.pdf}}%
    \put(0.40329655,0.27158871){\makebox(0,0)[lt]{\lineheight{1.10000002}\smash{\begin{tabular}[t]{l}$\cont_+(t)$\end{tabular}}}}%
    \put(0.40717893,0.17128351){\makebox(0,0)[lt]{\lineheight{1.10000002}\smash{\begin{tabular}[t]{l}$\cont_-(t)$\end{tabular}}}}%
    \put(0.82558859,0.17363275){\makebox(0,0)[lt]{\lineheight{1.10000002}\smash{\begin{tabular}[t]{l}$t_-$\end{tabular}}}}%
    \put(0.82170622,0.27395241){\makebox(0,0)[lt]{\lineheight{1.10000002}\smash{\begin{tabular}[t]{l}$t_+$\end{tabular}}}}%
    \put(0.11598081,0.35208413){\makebox(0,0)[lt]{\lineheight{1.10000002}\smash{\begin{tabular}[t]{l}$\Im z$\end{tabular}}}}%
    \put(0.89805559,0.19900802){\makebox(0,0)[lt]{\lineheight{1.10000002}\smash{\begin{tabular}[t]{l}$\Re z$\end{tabular}}}}%
    \put(0,0){\includegraphics[width=\unitlength,page=2]{contour1.pdf}}%
  \end{picture}%
\endgroup%

%% file: figs/contour2.pdf_tex
\begingroup%
  \makeatletter%
  \providecommand\color[2][]{%
    \errmessage{(Inkscape) Color is used for the text in Inkscape, but the package 'color.sty' is not loaded}%
    \renewcommand\color[2][]{}%
  }%
  \providecommand\transparent[1]{%
    \errmessage{(Inkscape) Transparency is used (non-zero) for the text in Inkscape, but the package 'transparent.sty' is not loaded}%
    \renewcommand\transparent[1]{}%
  }%
  \providecommand\rotatebox[2]{#2}%
  \newcommand*\fsize{\dimexpr\f@size pt\relax}%
  \newcommand*\lineheight[1]{\fontsize{\fsize}{#1\fsize}\selectfont}%
  \ifx\svgwidth\undefined%
    \setlength{\unitlength}{152.55836907bp}%
    \ifx\svgscale\undefined%
      \relax%
    \else%
      \setlength{\unitlength}{\unitlength * \real{\svgscale}}%
    \fi%
  \else%
    \setlength{\unitlength}{\svgwidth}%
  \fi%
  \global\let\svgwidth\undefined%
  \global\let\svgscale\undefined%
  \makeatother%
  \begin{picture}(1,0.37621581)%
    \lineheight{1}%
    \setlength\tabcolsep{0pt}%
    \put(0,0){\includegraphics[width=\unitlength,page=1]{contour2.pdf}}%
    \put(0.40329655,0.27158898){\makebox(0,0)[lt]{\lineheight{1.10000002}\smash{\begin{tabular}[t]{l}$\cont_+'(t)$\end{tabular}}}}%
    \put(0.40717893,0.03940189){\makebox(0,0)[lt]{\lineheight{1.10000002}\smash{\begin{tabular}[t]{l}$\cont_-'(t)$\end{tabular}}}}%
    \put(0.82558859,0.04845126){\makebox(0,0)[lt]{\lineheight{1.10000002}\smash{\begin{tabular}[t]{l}$t_-$\end{tabular}}}}%
    \put(0.82170622,0.27395268){\makebox(0,0)[lt]{\lineheight{1.10000002}\smash{\begin{tabular}[t]{l}$t_+$\end{tabular}}}}%
    \put(0.11598081,0.3520844){\makebox(0,0)[lt]{\lineheight{1.10000002}\smash{\begin{tabular}[t]{l}$\Im z$\end{tabular}}}}%
    \put(0.89805559,0.1990083){\makebox(0,0)[lt]{\lineheight{1.10000002}\smash{\begin{tabular}[t]{l}$\Re z$\end{tabular}}}}%
    \put(0,0){\includegraphics[width=\unitlength,page=2]{contour2.pdf}}%
  \end{picture}%
\endgroup%